\pdfoutput=1
\documentclass[acmsmall,screen,nonacm]{acmart}

\usepackage{amsmath,amsfonts,amsthm}
\usepackage{algorithm}
\usepackage[noend]{algpseudocode}
\usepackage{booktabs,tabularx}
\usepackage{enumitem,xspace,xparse}
\usepackage[capitalize,noabbrev]{cleveref}

\makeatletter
\providecommand{\theHALG@line}{}
\renewcommand{\theHALG@line}{\thealgorithm.\arabic{ALG@line}}
\makeatother

\newtheorem{theorem}{Theorem}[section]
\newtheorem{proposition}{Proposition}[section]
\newtheorem{lemma}[theorem]{Lemma}
\newtheorem{definition}[theorem]{Definition}
\newtheorem{corollary}[theorem]{Corollary}

\newcommand{\cC}{\mathcal{C}}
\newcommand{\cE}{\mathcal{E}}
\newcommand{\cM}{\mathcal{M}}
\newcommand{\cO}{\mathcal{O}}
\newcommand{\cV}{\mathcal{V}}
\newcommand{\cZ}{\mathcal{Z}}
\newcommand{\N}{\mathbb{N}}
\newcommand{\R}{\mathbb{R}}
\newcommand{\Z}{\mathbb{Z}}

\newcommand{\rangeint}[2]{\{#1, \ldots, #2\}}
\newcommand{\norm}[1]{\lVert {#1} \rVert}
\newcommand{\PAREN}[1]{{\left( {#1} \right)}}
\newcommand{\paren}[1]{{( {#1} )}}
\newcommand{\floor}[1]{{\lfloor {#1} \rfloor}}
\newcommand{\ceil}[1]{{\lceil {#1} \rceil}}
\newcommand{\card}[1]{\lvert {#1} \rvert}
\newcommand{\abs}[1]{\lvert #1 \rvert}
\newcommand{\SET}[1]{\left\{ {#1} \right\}}
\newcommand{\set}[1]{\{ {#1} \}}

\newcommand{\eps}{\varepsilon}
\newcommand{\Prob}[1]{\ensuremath{\Pr\left[#1\right]}}
\DeclareMathOperator*{\Expectation}{\mathbb{E}}
\newcommand{\E}[1]{\ensuremath{\Expectation\left[#1\right]}}
\NewDocumentCommand\LapNoise{ m g }{
  \ensuremath{
    \IfNoValueTF{#2}
    {\operatorname{\mathbb{L}ap}\left( {#1} \right)}
    {\operatorname{\mathbb{L}ap}\left( {#1}, {#2} \right)}
  }
}
\newcommand{\Binomial}[2]{\operatorname{Binomial}(#1,#2)}
\newcommand{\Bernoulli}[1]{\operatorname{Bernoulli}(#1)}
\newcommand{\indicator}[1]{\mathbf{1}\{#1\}}

\newcommand{\DataDomain}{\mathcal{D}}
\newcommand{\DataSet}{\mathcal{X}}
\newcommand{\length}{h}
\NewDocumentCommand{\freq}{ o m }{%
  \IfNoValueTF{#1}{f\paren{#2}}{f_{#1}\paren{#2}}%
}
\newcommand{\depth}{\mathrm{depth}}
\newcommand{\Path}{\mathcal{P}}

\newcommand{\FullTrie}{\mathcal{T}}
\newcommand{\Tree}{T}
\newcommand{\Subtree}[1]{\Tree_{#1}}
\newcommand{\CandTree}{S}
\newcommand{\CandFamily}{\mathcal{S}}
\newcommand{\OutTree}{\hat{\Tree}}
\NewDocumentCommand{\OutHeavyTree}{ o }{%
  \IfNoValueTF{#1}{\hat{\Tree}_{\ge\tau}}{\hat{\FullTrie}^{(#1)}_{\ge\tau}}%
}
\newcommand{\OutFullHeavyTree}{\hat{\FullTrie}_{\ge\tau}}
\newcommand{\Core}{\mathcal{C}}
\newcommand{\Root}{r}
\newcommand{\ch}[1]{\operatorname{ch}\paren{#1}}
\NewDocumentCommand{\HeavyTree}{ o m }{%
  \IfNoValueTF{#1}{\Tree_{\ge #2}}{\Tree_{#1,\ge #2}}%
}
\NewDocumentCommand{\FullHeavyTree}{ o m }{%
  \IfNoValueTF{#1}{\FullTrie_{\ge #2}}{\FullTrie_{#1,\ge #2}}%
}

\newcommand{\InBound}[1]{\partial_{\mathrm{in}} #1}
\newcommand{\OutBound}[1]{\partial_{\mathrm{out}} #1}
\NewDocumentCommand{\AntichainFamily}{ o }{%
  \IfNoValueTF{#1}{\mathcal{A}}{\mathcal{A}_{#1}}%
}
\newcommand{\Marks}[1]{M\paren{#1}}
\newcommand{\OutMarks}{\widehat{M}}
\newcommand{\AncEvent}[1]{\mathcal{E}_{#1}}
\NewDocumentCommand{\Loss}{ o m }{%
  \IfNoValueTF{#1}{L\paren{#2}}{L_{#1}\paren{#2}}%
}

\newcommand{\TreeEM}{TreeEM\xspace}
\newcommand{\PrunedTreeEM}{PrunedTreeEM\xspace}

\providecommand{\showISBNx}[1]{ISBN~#1.}
\authorsaddresses{}

\begin{document}

\title{Hierarchies for Free: Optimal Pure-DP Heavy Hitters on Trees}

\author{Christian Janos Lebeda}
\email{lebeda@di.ku.dk}
\orcid{0000-0001-9517-8466}
\affiliation{%
  \institution{Department of Computer Science, University of Copenhagen}
  \city{Copenhagen}
  \country{Denmark}
}

\author{Hao Wu}
\email{hao.wu1@uwaterloo.ca}
\orcid{0000-0003-2853-5034}
\affiliation{%
  \institution{Cheriton School of Computer Science, University of Waterloo}
  \city{Waterloo}
  \country{Canada}
}

\begin{abstract}
Finding heavy hitters among $n$ records over a large domain of size $d$ under $\eps$-differential privacy is a classical problem whose optimal additive error is $\Theta(\tfrac{1}{\eps}(\length + \ln\tfrac{1}{\beta}))$ with failure probability $\beta$ and $\length \doteq \log_2 d$.
In this paper, we study its hierarchical generalization
on the binary trie: representing each element by its $\length$-bit binary expansion, we aim to simultaneously identify all prefixes whose frequencies exceed a threshold $\tau > 0$ up to additive error $\alpha$.

We show that discovering all frequent prefixes is asymptotically no harder than single-level heavy hitters: we achieve the same error $\alpha \in O(\tfrac{1}{\eps}(\length + \ln\tfrac{1}{\beta}))$.
Moreover, our $\eps$-DP mechanism, \PrunedTreeEM, runs in $O(n\length)$ expected time and space, avoiding any polynomial dependence on $d = 2^\length$.
\PrunedTreeEM first privately prunes the trie via top-down exploration into a compact candidate subtree, and then applies a tailored exponential mechanism on that subtree.
Our framework extends to general public rooted trees via a standard binarization reduction, and remains asymptotically optimal for complete trees of arbitrary branching factor.
\end{abstract}



\maketitle

\section{Introduction}
\label{sec:introduction}

We consider the problem of \emph{differentially private frequent-prefix discovery} (or \emph{heavy-node classification}) on a public binary trie $\FullTrie$ of height $\length = \log_2 d$, whose $d$ leaves represent elements of a public domain $\DataDomain = \rangeint{0}{d-1}$.
A private dataset $\DataSet$ consists of $n$ records, one per participant, where each record maps to a leaf of $\FullTrie$ and increments the count along its root-to-leaf path; thus the frequency $\freq{v}$ of a node $v\in\FullTrie$ is the number of records sharing prefix $v$.
This hierarchical counting structure arises naturally across IP prefix monitoring, geographic hierarchies, categorical taxonomies, and string-prefix analytics, and serves as a fundamental primitive underlying hierarchical histograms and heavy hitters~\citep{DBLP:conf/vldb/CormodeKMS03,DBLP:journals/corr/abs-2606-13563}, frequent-substring mining~\citep{DBLP:conf/cikm/BonomiX13,DBLP:journals/pacmmod/BernardiniBGS25,DBLP:journals/corr/abs-2603-09166}, spatial hierarchical decompositions~\citep{DBLP:conf/sigmod/ZhangXX16}, and private decision trees and random forests~\citep{DBLP:journals/corr/abs-2605-22756}.

Because a child's frequency never exceeds its parent's, the set of frequent prefixes above any threshold naturally forms an \emph{ancestor-closed subtree} of $\FullTrie$ (i.e. the subtree contains all ancestors of each of its nodes).
Given a public threshold $\tau > 0$ and a failure probability $\beta\in(0,1)$, our goal is to minimize simultaneous two-sided classification error under \emph{pure $\eps$-differential privacy}~\citep{DBLP:conf/tcc/DworkMNS06}. In particular, we output an ancestor-closed subtree $\OutFullHeavyTree\subseteq\FullTrie$ such that, with probability at least $1-\beta$,
\[
    \FullHeavyTree{\tau+\alpha}
    \ \subseteq\
    \OutFullHeavyTree
    \ \subseteq\
    \FullHeavyTree{\tau-\alpha} ,
\]
where $\FullHeavyTree{a}$ denotes the set of nodes in $\FullTrie$ with frequency at least $a$.

\begin{table}[t]
    \caption{Frequent-prefix discovery under pure $\eps$-DP with success probability at least $1-\beta$, for $0<\eps\le 1$ and trie height $\length=\log_2 d$.}
    \label{tab:prefix-discovery-bounds}
    \centering
    \small
    \renewcommand{\arraystretch}{1.25}
    \renewcommand{\tabularxcolumn}[1]{m{#1}}
    \begin{tabularx}{\linewidth}{@{}>{\raggedright\arraybackslash}Xcc@{}}
        \toprule
        Method & Two-sided error $\alpha$ & Running time \\
        \midrule
        Laplace mechanism with basic composition~\citep{DBLP:journals/fttcs/DworkR14}
            & $O\!\left(\tfrac{\length}{\eps}\bigl(\length+\ln\tfrac{1}{\beta}\bigr)\right)$ & $O(n + d)$ \\
        Basic composition~\citep{DBLP:journals/fttcs/DworkR14} + sparse histograms~\citep{DBLP:conf/icdt/CormodePST12,DBLP:journals/pacmmod/KerschbaumLW26}
            & $O\!\left(\tfrac{\length}{\eps}\bigl(\length+\ln\tfrac{1}{\beta}\bigr)\right)$ & $O(n\length)$ \\
        PrivTree~\citep{DBLP:conf/sigmod/ZhangXX16} (two-sided calibration)
            & $O\!\left(\tfrac{\length}{\eps}\bigl(\ln n+\ln\tfrac{1}{\beta}\bigr)\right)$ & $O(n\length)$ \\
        Lumberjack~\citep{DBLP:journals/corr/abs-2605-22756} + sparse histograms~\citep{DBLP:conf/icdt/CormodePST12,DBLP:journals/pacmmod/KerschbaumLW26}
            & $O\!\left(\tfrac{\ln \length}{\eps}\bigl(\length+\ln\tfrac{1}{\beta}\bigr)\right)$ & $O(n\length)$ \\
        \midrule
        \TreeEM (ours, Thm.~\ref{thm:boundary-sampling})
            & $O\!\left(\tfrac{1}{\eps}\bigl(\length+\ln\tfrac{1}{\beta}\bigr)\right)$ & $O(n+d)$ \\
        \PrunedTreeEM (ours, Thm.~\ref{thm:two-stage-prefix-discovery})
            & $O\!\left(\tfrac{1}{\eps}\bigl(\length+\ln\tfrac{1}{\beta}\bigr)\right)$ & $O(n\length)$ \\
        \midrule
        Lower bound~\citep{DBLP:journals/jpc/BalcerV19}
            & $\Omega\!\left(\tfrac{1}{\eps}\bigl(\length+\ln\tfrac{1}{\beta}\bigr)\right)$ & --- \\
        \bottomrule
    \end{tabularx}
    \par\smallskip
    \begin{minipage}{\linewidth}
        \footnotesize
        All running times include processing the input records.
        Derivations of the last three baseline bounds appear in Appendix~\ref{app:baseline-bounds}.
    \end{minipage}
\end{table}

Achieving small additive error $\alpha$ and low computational cost simultaneously faces two intertwined difficulties.
First, adding or removing a single record shifts counts by $1$ along an entire root-to-leaf path of length $\length$, so naive node-by-node testing or level-wise counting accumulates privacy loss across levels.
Second, the full public trie contains $\card{\FullTrie} = 2d-1$ nodes, whereas the $n$ records touch at most $O(n\length)$ prefixes (so $\card{\FullHeavyTree{\tau}} = O(n\length)$); because $d = 2^\length$ grows exponentially in $\length$ (e.g., $d = 2^{128}$ for IPv6 addresses), scanning the entire trie can be computationally prohibitive.

Recent work has made substantial progress on simultaneous tree classification~\citep{DBLP:conf/icalp/GhaziK0M023}.
Under \emph{approximate} $(\eps,\delta)$-DP, several mechanisms~\citep{DBLP:journals/corr/abs-2605-22756,DBLP:journals/corr/abs-2610-10075} achieve sub-logarithmic error dependence on the tree height $\length$.
Under the stronger guarantee of \emph{pure $\eps$-DP}, however, existing approaches---including level-wise sparse histograms~\citep{DBLP:conf/icdt/CormodePST12,DBLP:journals/pacmmod/KerschbaumLW26},
PrivTree~\citep{DBLP:conf/sigmod/ZhangXX16} tuned to suppress false positives, and pure-DP adaptations of Lumberjack~\citep{DBLP:journals/corr/abs-2605-22756}---all incur extra factors depending on $\length$ above the known $\Omega(\tfrac{1}{\eps}(\length + \ln\tfrac{1}{\beta}))$ lower bound~\citep{DBLP:journals/jpc/BalcerV19}.
This leaves open a natural question:
\par\addvspace{\baselineskip}
\noindent\hspace*{\parindent}\vrule width 0.5pt\hspace{0.8em}%
\begin{minipage}{\dimexpr\linewidth-2\parindent-0.8em-0.5pt\relax}
    \textbf{Research Question.}\enspace
    Under $\eps$-DP, can we close this gap to achieve error $\alpha = O(\tfrac{1}{\eps}(\length + \ln\tfrac{1}{\beta}))$ while visiting only $O(\card{\FullHeavyTree{\tau}} + 1)$ nodes?
\end{minipage}\par
\addvspace{\baselineskip}

\subsubsection*{\bf Our Contributions.}

We answer this question affirmatively via a modular two-stage framework built from two standalone pure-DP primitives (see Table~\ref{tab:prefix-discovery-bounds} for a comparison with prior methods):

\begin{itemize}[leftmargin=6mm,itemsep=4pt,label=$\circ$]
    \item \textbf{Private classification on a public tree (Section~\ref{sec:boundary-sampling}).}
    We design a pure $\eps$-DP exponential mechanism (\TreeEM) over candidate subtrees of $\FullTrie$ with a tailored sensitivity-one loss function.
    Although there are $2^{\Theta(d)}$ candidate subtrees, we give an exact $O(d)$-time sampler (Algorithm~\ref{alg:boundary-sampling}) and prove optimal simultaneous two-sided error $\alpha = O(\tfrac{1}{\eps}(\length + \ln\tfrac{1}{\beta}))$ (Theorem~\ref{thm:boundary-sampling}).
    This closes the error gap on $\FullTrie$, albeit in $O(n + d)$ time and $O(d)$ space.

    \item \textbf{Candidate shrinking via top-down exploration (Section~\ref{sec:algorithm}).}
    To eliminate the $O(d)$ overhead on $\FullTrie$, we present a pure $\eps$-DP top-down exploration mechanism (Algorithm~\ref{alg:private-trie-exploration}) that shrinks $\FullTrie$ to a compact ancestor-closed candidate subtree retaining $\FullHeavyTree{\tau+\alpha}$ with $\alpha = O(\tfrac{1}{\eps}(\length + \ln\tfrac{1}{\beta}))$, while visiting and outputting $O(\card{\FullHeavyTree{\tau}}+1)$ nodes in expectation---and $O(\card{\FullHeavyTree{\tau}} + \ln\tfrac{1}{\gamma})$ with probability at least $1-\gamma$ (Theorem~\ref{thm:private-trie-exploration-guarantees}).

    \item \textbf{Two-stage discovery and general trees (\cref{sec:two-stage} and \cref{app:general-trees}).}
    Composing top-down exploration on $\FullTrie$ with \TreeEM on the resulting candidate subtree yields a pure $\eps$-DP mechanism (\PrunedTreeEM, Theorem~\ref{thm:two-stage-prefix-discovery}) that achieves optimal two-sided error $\alpha = O(\tfrac{1}{\eps}(\length + \ln\tfrac{1}{\beta}))$ while visiting only $O(\card{\FullHeavyTree{\tau}} + 1)$ nodes in expectation and running in $O(n\length)$ expected time and space.
    Via a standard binarization reduction, the same framework extends to general public rooted trees of arbitrary branching factor $k$ (Corollary~\ref{cor:general-trees}), remaining asymptotically optimal for complete $k$-ary trees.
\end{itemize}

\subsubsection*{\bf Organization.}
  Section~\ref{sec:problem} formalizes the problem setup and notation.
  Section~\ref{sec:boundary-sampling} develops \TreeEM for optimal-error classification on a public tree, and Section~\ref{sec:algorithm} presents top-down trie exploration for candidate shrinking.
  Section~\ref{sec:two-stage} combines the two stages into \PrunedTreeEM, while Section~\ref{app:general-trees} extends our framework to general public rooted trees and Section~\ref{sec:related-work} reviews related work.

\section{Problem Setup and Preliminaries}
\label{sec:problem}

\subsubsection*{\bf Data and prefix counts.}
Let $\DataDomain=\rangeint{0}{d-1}$ be a public domain (w.l.o.g., assume $d$ is a power of $2$), and let $\DataSet=\{x_1, x_2, \ldots, x_n\}$ be a multiset of $n$ elements from $\DataDomain$, with one contribution $x_i\in\DataDomain$ per participant.

\begin{definition}[Public binary trie]
\label{def:public-trie}
    Represent each element of $\DataDomain$ by its $\length$-bit binary expansion, where $\length=\log_2 d$.
    The \emph{public binary trie} $\FullTrie$ is the complete binary tree of height $\length$ whose nodes are the binary prefixes $\bigcup_{k=0}^{\length}\{0,1\}^k$: the root $\Root$ is the empty prefix, each internal node $u$ has two children $u0,u1\in\FullTrie$, and the $d$ leaves at depth $\length$ correspond to the elements of $\DataDomain$.
\end{definition}

\begin{definition}[Prefix frequency]
\label{def:prefix-frequency}
    For a node $v\in\FullTrie$ and $x\in\DataDomain$, write $v\preceq x$ if $v$ is a prefix of the binary expansion of $x$.
    The \emph{frequency} of $v$ on $\DataSet=\{x_1, \ldots, x_n\}$ is
    \[
        \freq[\DataSet]{v} = \sum_{i=1}^{n} \indicator{v\preceq x_i}.
    \]
\end{definition}

Thus $\freq[\DataSet]{\Root}=n$, and $\freq[\DataSet]{v}=\freq[\DataSet]{v0}+\freq[\DataSet]{v1}$ at every internal node $v$.
When the dataset $\DataSet$ is clear from context, we omit the subscript and write $\freq{v}=\freq[\DataSet]{v}$.
Our goal is to identify frequent prefixes (heavy hitters on $\FullTrie$) in a differentially private manner, formalized below.

\subsubsection*{\bf Frequent prefixes and additive error.}
Given a public threshold $\tau\ge 0$, for any $a\in\R$, define
\[
    \FullHeavyTree[\DataSet]{a}=\{v\in\FullTrie:\freq[\DataSet]{v}\ge a\},
\]
abbreviated $\FullHeavyTree{a}=\{v\in\FullTrie:\freq{v}\ge a\}$ when $\DataSet$ is fixed.
Since counts are nonincreasing down every path from $\Root$, $\FullHeavyTree[\DataSet]{a}$ is \emph{ancestor-closed} (meaning that whenever $v\in\FullHeavyTree[\DataSet]{a}$, every ancestor of $v$ on the path from $\Root$ to $v$ also lies in $\FullHeavyTree[\DataSet]{a}$).
The ideal output is thus $\FullHeavyTree[\DataSet]{\tau}$, and we represent a mechanism's output by an ancestor-closed subtree $\OutFullHeavyTree\subseteq\FullTrie$ (allowing $\OutFullHeavyTree=\emptyset$), labeling nodes in $\OutFullHeavyTree$ as Heavy and nodes outside $\OutFullHeavyTree$ as Light.
Because differential privacy requires randomization, exact recovery of $\FullHeavyTree[\DataSet]{\tau}$ is impossible in general; we therefore allow an additive slack $\alpha\ge 0$ around the threshold $\tau$.

\begin{definition}[$(\tau,\alpha,\beta)$-frequent prefix discovery]
\label{def:frequent-prefix-discovery}
    Given threshold $\tau\ge 0$, additive error $\alpha\ge 0$, and failure probability $\beta\in(0,1)$, a mechanism $\cM$ solves \emph{$(\tau,\alpha,\beta)$-frequent prefix discovery} if, for every $\DataSet$, it outputs an ancestor-closed subtree $\OutFullHeavyTree=\cM(\DataSet)\subseteq\FullTrie$ satisfying
    \begin{equation}\label{eq:prefix-discovery-margin}
        \FullHeavyTree[\DataSet]{\tau+\alpha}\ \subseteq\ \OutFullHeavyTree\ \subseteq\ \FullHeavyTree[\DataSet]{\tau-\alpha}
    \end{equation}
    with probability at least $1-\beta$ (so every node with count at least $\tau+\alpha$ is labeled Heavy and every node with count strictly below $\tau-\alpha$ is labeled Light).
\end{definition}

\subsubsection*{\bf Differential privacy.}
Two datasets $\DataSet,\DataSet'$ are neighbors if one is obtained from the other by adding or removing a single element $x\in\DataDomain$. By Definition~\ref{def:prefix-frequency}, this changes frequencies by one along the root-to-leaf path of $x$ in $\FullTrie$ and nowhere else.

\begin{definition}[$\eps$-Differential Privacy~\citep{DBLP:conf/tcc/DworkMNS06}]
\label{def:DifferentialPrivacy}
    For $\eps>0$, a randomized mechanism $\cM$ with output space $\cZ$ is \emph{purely $\eps$-differentially private} (or \emph{$\eps$-DP}) if, for all neighboring datasets $\DataSet,\DataSet'$ and every measurable set $E\subseteq\cZ$,
    \[
        \Prob{\cM(\DataSet)\in E}\le e^\eps\Prob{\cM(\DataSet')\in E}.
    \]
\end{definition}

Combining the accuracy requirement of Definition~\ref{def:frequent-prefix-discovery} with the privacy guarantee of Definition~\ref{def:DifferentialPrivacy} yields the formal problem studied in this paper.

\begin{definition}[Private frequent-prefix discovery]
\label{def:private-frequent-prefix}
    Given $\FullTrie$, threshold $\tau\ge 0$, privacy budget $\eps>0$, additive error $\alpha\ge 0$, and failure probability $\beta\in(0,1)$, a mechanism $\cM$ solves \emph{private frequent-prefix discovery} (or \emph{private classification on $\FullTrie$}) if it is purely $\eps$-DP under add/remove adjacency and solves $(\tau,\alpha,\beta)$-frequent prefix discovery (Definition~\ref{def:frequent-prefix-discovery}).
\end{definition}

\subsubsection*{\bf Standard DP primitives.}
We recall the Laplace distribution and the exponential mechanism below; standard pure-DP properties (post-processing, basic composition, and the Laplace mechanism) are collected in Appendix~\ref{app:dp-basics} for completeness.

\begin{definition}[Laplace distribution]
\label{def:laplace}
    For scale $b > 0$, the \emph{Laplace distribution} $\LapNoise{b}$ has probability density $p(z) = \frac{1}{2b}e^{-\abs{z}/b}$ for $z \in \R$.
\end{definition}

\begin{lemma}[Exponential mechanism~\citep{DBLP:conf/focs/McSherryT07}]
\label{lem:exponential-mechanism}
    Let $\cO$ be a finite output space, and let $L$ be a loss function assigning a value $\Loss[\DataSet]{o} \in \R$ to each dataset $\DataSet$ and output $o \in \cO$, with global sensitivity $\Delta = \max_{\DataSet \sim \DataSet',\, o \in \cO} \abs{\Loss[\DataSet]{o} - \Loss[\DataSet']{o}}$ over all neighboring datasets $\DataSet \sim \DataSet'$.
    For $\eps > 0$, the mechanism $\cM$ that outputs $o \in \cO$ with probability
    \[
        \Prob{\cM(\DataSet) = o}
        = \frac{\exp\!\left(-\tfrac{\eps}{2\Delta} \Loss[\DataSet]{o}\right)}{\sum_{o' \in \cO} \exp\!\left(-\tfrac{\eps}{2\Delta} \Loss[\DataSet]{o'}\right)}
    \]
    is $\eps$-DP.
    Moreover, for every $\beta \in (0, 1)$, with probability at least $1 - \beta$,
    \[
        \Loss[\DataSet]{\cM(\DataSet)}
        \le \min_{o \in \cO} \Loss[\DataSet]{o} + \frac{2\Delta}{\eps}\ln\frac{\card{\cO}}{\beta}.
    \]
\end{lemma}

\section{Private classification on a public tree}
\label{sec:boundary-sampling}

In this section, we temporarily set computational efficiency aside and ask how small the classification error can be under pure $\eps$-DP on the full binary trie $\FullTrie$.
We answer this question with \TreeEM, an $\eps$-DP exponential mechanism that achieves simultaneous two-sided error $O(\tfrac{1}{\eps}(\length+\ln\tfrac{1}{\beta}))$ on $\FullTrie$---matching the known lower bound~\citep{DBLP:journals/jpc/BalcerV19}---at the cost of $O(n + d)$ time and space.
In Section~\ref{sec:two-stage}, we will combine \TreeEM with the private top-down pruning algorithm of Section~\ref{sec:algorithm} to reduce the running time from $O(n + d)$ to $O(n\length)$ while preserving this optimal error.

\paragraph{Motivation and challenges.}
To see why achieving $O(\tfrac{1}{\eps}(\length+\ln\tfrac{1}{\beta}))$ error on $\FullTrie$ is challenging, consider the simplest baseline on the full trie.
Because adding or removing a single record shifts counts by $1$ along one root-to-leaf path (across all $\length+1$ levels), the count vector over $\FullTrie$ has $\ell_1$-sensitivity $\length+1$.
By the standard Laplace mechanism~\citep{DBLP:conf/tcc/DworkMNS06} (Lemma~\ref{lem:laplace-mechanism}), adding independent $\LapNoise{(\length+1)/\eps}$ noise to every node of $\FullTrie$ is $\eps$-DP; thresholding the noisy counts (and enforcing ancestor-closure by post-processing) then yields simultaneous two-sided error $\tfrac{\length+1}{\eps}\ln\tfrac{2d-1}{\beta} = \Theta(\tfrac{\length}{\eps}(\length+\ln\tfrac{1}{\beta}))$ via a union bound over all nodes in $\FullTrie$---an extra factor of $\length$ above the lower bound.
Even more sophisticated level-wise or top-down pure-DP baselines retain an extra error factor of $\length$, $\ln n$, or $\ln\length$ (see Table~\ref{tab:prefix-discovery-bounds}).

To break through this level-by-level barrier, we instead treat the entire ancestor-closed subtree as a single candidate object and sample it directly via the exponential mechanism (Lemma~\ref{lem:exponential-mechanism}).
Applying the exponential mechanism to the family of ancestor-closed subtrees of $\FullTrie$, however, raises three intertwined challenges.
First, applying the exponential mechanism requires designing a loss function, and a naive loss that sums node-wise classification errors over all $v\in\FullTrie$ has global sensitivity $\Theta(\length)$ rather than $O(1)$.
Second, the full trie $\FullTrie$ contains $2^{\Theta(d)}$ ancestor-closed subtrees; plugging this $\Theta(\length)$ sensitivity and candidate-space size into the standard utility bound of Lemma~\ref{lem:exponential-mechanism} yields a vacuous error of $\Omega(\length d/\eps)$ (and still $\Omega(d/\eps)$ even with $O(1)$ sensitivity), exponentially worse than our target $O(\tfrac{1}{\eps}(\length+\ln\tfrac{1}{\beta}))$.
Third, explicitly enumerating $2^{\Theta(d)}$ subtrees is infeasible even when $O(d)$ time is allowed.

\subsubsection*{\bf Main result.}
We resolve all three challenges simultaneously with \TreeEM (Theorem~\ref{thm:boundary-sampling}).
Rather than restricting to the full trie $\FullTrie$, we formulate and analyze the mechanism for any fixed nonempty ancestor-closed subtree $\Tree\subseteq\FullTrie$, allowing Section~\ref{sec:two-stage} to invoke it directly on the compact candidate subtree produced by Section~\ref{sec:algorithm}.

\begin{theorem}\label{thm:boundary-sampling}
Given a fixed nonempty ancestor-closed subtree $\Tree\subseteq\FullTrie$, a threshold $\tau\ge 0$, and $\eps>0$, there exists an $\eps$-DP exponential mechanism, \TreeEM (Algorithm~\ref{alg:boundary-sampling} in Section~\ref{subsec:boundary-sampling-alg}), under add/remove adjacency that outputs an ancestor-closed subtree $\OutHeavyTree\subseteq\Tree$ (allowing $\OutHeavyTree=\emptyset$) such that, for every $\beta\in(0,1)$ and $\alpha_\beta=\frac{2}{\eps}\ln\frac{\card{\Tree}}{\beta}$,
\[
    \Prob{\HeavyTree{\tau+\alpha_\beta}\subseteq\OutHeavyTree\subseteq\HeavyTree{\tau-\alpha_\beta}}
    \ge 1-\beta ,
\]
where $\HeavyTree{a}=\SET{v\in\Tree:\freq{v}\ge a}$ for $a\in\R$.
Moreover, given the node counts $\{\freq{v}\}_{v\in\Tree}$, $\OutHeavyTree$ can be sampled in $O(\card{\Tree})$ time and space.
\end{theorem}

In particular, for $\Tree=\FullTrie$ (where $\card{\FullTrie}=2d-1$), all node counts can be computed from $\DataSet$ in $O(n+d)$ time (tallying leaf counts in $O(n)$ time and summing bottom-up in $O(d)$ time), so \TreeEM achieves simultaneous two-sided error $\tfrac{2}{\eps}\ln\tfrac{2d-1}{\beta} = O(\tfrac{1}{\eps}(\length+\ln\tfrac{1}{\beta}))$ on $\FullTrie$ in $O(n+d)$ time and $O(d)$ space.

\subsubsection*{\bf Overview and roadmap.}
The unifying idea behind \TreeEM is to represent each candidate subtree by the boundary of nodes it misclassifies, which forms an \emph{antichain} (at most one node per root-to-leaf path).
Because every record alters counts along a single path, charging errors only on this boundary reduces the loss sensitivity to $1$ (Section~\ref{subsec:boundary-loss}).
Crucially, the exponential-mechanism weight of an antichain factors across its nodes, and disjoint subtrees have no ancestor--descendant conflicts; as a result, once a node is excluded from the misclassified boundary, its child subtrees can be sampled \emph{independently}.
Section~\ref{subsec:boundary-sampling-alg} exploits this conditional independence to sample an exact antichain top-down in $O(\card{\Tree})$ time via bottom-up partition functions, and Section~\ref{subsec:boundary-utility} uses the same decomposition to bound each node's marginal misclassification probability directly---replacing the naive union bound over $2^{\Theta(\card{\Tree})}$ subtrees with a union bound over only $\card{\Tree}$ nodes to complete the proof of Theorem~\ref{thm:boundary-sampling}.

\subsection{Boundary loss and misclassified boundary}
\label{subsec:boundary-loss}

Let $\CandFamily$ be the family of all ancestor-closed subtrees $\CandTree\subseteq\Tree$ (again allowing $\CandTree=\emptyset$).
Our goal is to apply the exponential mechanism directly over $\CandFamily$: we assign a loss $\Loss[\DataSet]{\CandTree}$ to every candidate $\CandTree\in\CandFamily$ and sample $\OutHeavyTree\in\CandFamily$ with probability proportional to $\exp\bigl(-\frac{\eps}{2}\Loss[\DataSet]{\CandTree}\bigr)$.

A natural first attempt at defining $\Loss[\DataSet]{\CandTree}$ is to sum the node-wise classification errors over all $v\in\Tree$.
However, adding or removing a single record shifts counts by $1$ along an entire root-to-leaf path in $\Tree$ (of length up to $\length$), giving a full-tree sum global sensitivity $\Theta(\length)$ rather than $O(1)$.

To keep the sensitivity $O(1)$, we charge a candidate $\CandTree\in\CandFamily$ only along the boundary separating $\CandTree$ from $\Tree\setminus\CandTree$.
Specifically, let $\InBound{\CandTree}$ denote the \emph{inner boundary} of $\CandTree$ (the leaves of $\CandTree$, namely nodes in $\CandTree$ with no child in $\CandTree$) and let $\OutBound{\CandTree}$ denote its \emph{outer boundary} (nodes in $\Tree\setminus\CandTree$ whose parent lies in $\CandTree$), with $\InBound{\emptyset}=\emptyset$ and $\OutBound{\emptyset}=\{\Root\}$.
Both $\InBound{\CandTree}$ and $\OutBound{\CandTree}$ are \emph{antichains} in $\Tree$---sets of nodes with no ancestor--descendant pairs, so that every path from $\Root$ intersects each boundary at most once.

Even on the boundary, charging only one side is insufficient: penalizing only $\InBound{\CandTree}$ fails to penalize false negatives (any ancestor-closed subset of $\HeavyTree{\tau}$, including $\CandTree=\emptyset$, would have loss $0$), whereas penalizing only $\OutBound{\CandTree}$ fails to penalize false positives ($\CandTree=\Tree$ would have loss $0$).
We therefore charge both boundaries using one-sided positive parts $x_+=\max\{x,0\}$:
\begin{equation}\label{eq:boundary-loss}
    \Loss[\DataSet]{\CandTree}
    \doteq
    \sum_{v\in\InBound{\CandTree}}\bigl(\tau-\freq[\DataSet]{v}\bigr)_+
    +
    \sum_{v\in\OutBound{\CandTree}}\bigl(\freq[\DataSet]{v}-\tau\bigr)_+ .
\end{equation}
Here $(\tau-\freq[\DataSet]{v})_+$ penalizes Light leaves retained on $\InBound{\CandTree}$ ($\freq[\DataSet]{v}<\tau$), while $(\freq[\DataSet]{v}-\tau)_+$ penalizes Heavy nodes excluded on $\OutBound{\CandTree}$ ($\freq[\DataSet]{v}>\tau$).
It is immediate that $\Loss[\DataSet]{\HeavyTree{\tau}} = 0$.
Since both $\InBound{\CandTree}$ and $\OutBound{\CandTree}$ are antichains, it is straightforward that $\Loss[\DataSet]{\CandTree}$ has global sensitivity at most $2$.
A refined observation, however, is that the two one-sided terms have opposite monotonicities in $\freq[\DataSet]{v}$, sharpening the sensitivity to $1$, as formalized below.

\begin{lemma}[Sensitivity of boundary loss]
\label{lem:boundary-loss-sensitivity}
    For all neighboring datasets $\DataSet\sim\DataSet'$ and every $\CandTree\in\CandFamily$,
    \[
        \abs{\Loss[\DataSet]{\CandTree} - \Loss[\DataSet']{\CandTree}} \le 1 .
    \]
\end{lemma}

\begin{proof}[Proof of Lemma~\ref{lem:boundary-loss-sensitivity}]
Adding a single record increments counts by $1$ along one path from $\Root$ and nowhere else; because $\InBound{\CandTree}$ and $\OutBound{\CandTree}$ are antichains, this path intersects each boundary at most once.
In Equation~\eqref{eq:boundary-loss}, the $\InBound{\CandTree}$ sum therefore decreases by at most $1$ and the $\OutBound{\CandTree}$ sum increases by at most $1$, while neither moves in the opposite direction.
Hence $\abs{\Loss[\DataSet]{\CandTree} - \Loss[\DataSet']{\CandTree}} \le 1$.
\end{proof}

Given privacy parameter $\eps>0$, \emph{boundary sampling} therefore draws $\OutHeavyTree\in\CandFamily$ according to
\begin{equation}\label{eq:boundary-sampling-dist}
    \Prob{\OutHeavyTree=\CandTree}
    \propto
    \exp\Bigl(-\frac{\eps}{2}\Loss[\DataSet]{\CandTree}\Bigr),
    \qquad
    \CandTree\in\CandFamily .
\end{equation}

\subsubsection*{\bf The misclassified boundary as an antichain.}
Fix the dataset $\DataSet$ and write $\freq{v}=\freq[\DataSet]{v}$ and $\Loss{\CandTree}=\Loss[\DataSet]{\CandTree}$.
For any candidate $\CandTree\in\CandFamily$, collect the boundary nodes that $\CandTree$ misclassifies into its \emph{misclassified boundary}:
\begin{equation}\label{eq:marks-def}
    \Marks{\CandTree}
    \doteq
    \SET{v\in\OutBound{\CandTree}:\freq{v}\ge\tau}
    \cup
    \SET{v\in\InBound{\CandTree}:\freq{v}<\tau} .
\end{equation}
Since $(\tau-\freq{v})_+=0$ for $\freq{v}\ge\tau$ and $(\freq{v}-\tau)_+=0$ for $\freq{v}\le\tau$, the boundary loss~\eqref{eq:boundary-loss} rewrites directly as
\begin{equation}\label{eq:loss-via-marks}
    \Loss{\CandTree}
    =
    \sum_{v\in\Marks{\CandTree}}\abs{\freq{v}-\tau} .
\end{equation}

Let $\AntichainFamily$ denote the family of all antichains in $\Tree$ (including $\emptyset$).
The key structural property for both our sampling algorithm (Section~\ref{subsec:boundary-sampling-alg}) and our accuracy analysis (Section~\ref{subsec:boundary-utility}) is that $\CandTree\mapsto\Marks{\CandTree}$ puts the candidate family $\CandFamily$ in one-to-one correspondence with $\AntichainFamily$.

\begin{lemma}[Antichain bijection]
\label{lem:antichain-char}
For every $\CandTree\in\CandFamily$, the misclassified boundary $\Marks{\CandTree}$ belongs to $\AntichainFamily$ and uniquely determines $\CandTree$.
Conversely, every antichain $A\in\AntichainFamily$ is the misclassified boundary of a unique ancestor-closed subtree $\CandTree(A)\in\CandFamily$.
\end{lemma}

\begin{proof}[Proof of Lemma~\ref{lem:antichain-char}]
To show that $\Marks{\CandTree}\in\AntichainFamily$, note first that $\OutBound{\CandTree}$ and $\InBound{\CandTree}$ are disjoint antichains, so it suffices to rule out ancestor--descendant pairs between the two subsets of $\Marks{\CandTree}$.
No node $u\in\OutBound{\CandTree}$ can be an ancestor of a node $w\in\InBound{\CandTree}\subseteq\CandTree$.
Conversely, no node $u\in\InBound{\CandTree}$ with $\freq{u}<\tau$ can be an ancestor of a node $w\in\OutBound{\CandTree}$ with $\freq{w}\ge\tau$, since counts are nonincreasing along every path from $\Root$.
Thus $\Marks{\CandTree}\in\AntichainFamily$.

For any $\CandTree\in\CandFamily$, a node $v\in\HeavyTree{\tau}$ is excluded from $\CandTree$ if and only if it has an ancestor (possibly $v$ itself) in $\OutBound{\CandTree}\cap\Marks{\CandTree}$, and a node $v\notin\HeavyTree{\tau}$ is included in $\CandTree$ if and only if it has a descendant (possibly $v$ itself) in $\InBound{\CandTree}\cap\Marks{\CandTree}$.
Thus $\Marks{\CandTree}$ uniquely determines $\CandTree$.
Conversely, given any antichain $A\in\AntichainFamily$, forming $\CandTree(A)$ from $\HeavyTree{\tau}$ by removing the subtrees of all nodes $u\in A\cap\HeavyTree{\tau}$ and adding the root-to-$u$ paths of all nodes $u\in A\setminus\HeavyTree{\tau}$ yields an ancestor-closed subtree (the antichain property ensures the two operations are disjoint) satisfying $\Marks{\CandTree(A)}=A$.
\end{proof}

Motivated by Equation~\eqref{eq:loss-via-marks}, define the loss of any antichain $A\in\AntichainFamily$ by $\Loss{A}\doteq\sum_{v\in A}\abs{\freq{v}-\tau}$, so that $\Loss{\CandTree}=\Loss{\Marks{\CandTree}}$ for every $\CandTree\in\CandFamily$.
By Lemma~\ref{lem:antichain-char}, sampling $\OutHeavyTree\in\CandFamily$ from Equation~\eqref{eq:boundary-sampling-dist} is equivalent to sampling its misclassified boundary $\OutMarks\doteq\Marks{\OutHeavyTree}\in\AntichainFamily$ according to
\begin{equation}\label{eq:antichain-sampling-equiv}
    \Prob{\OutMarks=A}
    =
    \Prob{\OutHeavyTree=\CandTree(A)}
    =
    \frac{\exp\bigl(-\frac{\eps}{2}\Loss{A}\bigr)}{\sum_{A'\in\AntichainFamily}\exp\bigl(-\frac{\eps}{2}\Loss{A'}\bigr)},
    \qquad
    A\in\AntichainFamily ,
\end{equation}
and reconstructing $\OutHeavyTree=\CandTree(\OutMarks)$.

\subsection{Top-down antichain sampling}
\label{subsec:boundary-sampling-alg}

Although the antichain family $\AntichainFamily$ can be exponentially large in $\card{\Tree}$, the additive form $\Loss{A}=\sum_{u\in A}\abs{\freq{u}-\tau}$ allows $\OutMarks$ to be sampled without enumerating $\AntichainFamily$.
Define the node weights $q_u \doteq e^{-\eps\abs{\freq{u}-\tau}/2}$ for $u\in\Tree$, so that the unnormalized weight of any antichain $A\in\AntichainFamily$ in Equation~\eqref{eq:antichain-sampling-equiv} factors as
\begin{equation}\label{eq:weight-factorization}
    e^{-\eps\Loss{A}/2}
    =
    \prod_{u\in A} q_u .
\end{equation}

For each node $v\in\Tree$, let $\Subtree{v}$ denote the downward-closed subtree of $\Tree$ rooted at $v$, and let $\AntichainFamily[v]\doteq\SET{A\in\AntichainFamily:A\subseteq\Subtree{v}}$ denote the family of antichains in $\Subtree{v}$ (so $\AntichainFamily[\Root]=\AntichainFamily$).
Since $\Subtree{v}$ already contains all descendants of $v$, the only nodes in $\Tree\setminus\Subtree{v}$ that are ancestors or descendants of nodes in $\Subtree{v}$ are the strict ancestors of $v$.
Consequently, if a strict ancestor of $v$ belongs to $\OutMarks$, the antichain property forces $\OutMarks\cap\Subtree{v}=\emptyset$.
Conversely, if no strict ancestor of $v$ belongs to $\OutMarks$, then $\OutMarks\setminus\Subtree{v}$ has no ancestor--descendant conflicts with $\Subtree{v}$, and the product weight~\eqref{eq:weight-factorization} splits as $\bigl(\prod_{u\in\OutMarks\setminus\Subtree{v}}q_u\bigr)\bigl(\prod_{u\in\OutMarks\cap\Subtree{v}}q_u\bigr)$.
Thus $\OutMarks\cap\Subtree{v}$ is conditionally independent of $\OutMarks\setminus\Subtree{v}$ and takes each value $A\in\AntichainFamily[v]$ with probability proportional to $\prod_{u\in A}q_u$.

Within $\AntichainFamily[v]$, any antichain $A$ either consists of $\{v\}$ alone (with weight $q_v$) or omits $v$, in which case $A$ decomposes across the disjoint child subtrees $\SET{\Subtree{w}}_{w\in\ch{v}}$ (where $\ch{v}$ denotes the set of children of $v$ in $\Tree$) and $\prod_{u\in A}q_u$ factors into the product of their respective weights.
This two-way split suggests sampling $\OutMarks$ \emph{top-down} from $\Root$, deciding at each reached node $v$ whether to select $v$ and stop or to recurse independently into its children.
The following lemma formalizes this top-down recursion.

\begin{lemma}[Subtree decomposition and conditional independence]
\label{lem:subtree-sampling}
For every node $v\in\Tree$, let $\AncEvent{v}$ denote the event that no strict ancestor of $v$ belongs to $\OutMarks$, and define the subtree partition function
\[
    Z_v \doteq \sum_{A\in\AntichainFamily[v]}\ \prod_{u\in A} q_u
\]
(where the empty antichain $A=\emptyset$ contributes $1$).
Then the following hold:
\begin{enumerate}[label=(\arabic*),leftmargin=7mm]
    \item Conditioned on $\AncEvent{v}$, for every $A\in\AntichainFamily[v]$,
    \[
        \Prob{\OutMarks\cap\Subtree{v}=A \;\middle|\; \AncEvent{v}}
        = \frac{1}{Z_v}\prod_{u\in A} q_u,
    \]
    and $\OutMarks\cap\Subtree{v}$ is conditionally independent of $\OutMarks\setminus\Subtree{v}$ given $\AncEvent{v}$.
    \item The partition function $Z_v$ and conditional selection probability at $v$ satisfy
    \[
        Z_v = q_v + \prod_{w\in\ch{v}} Z_w,
        \qquad
        \Prob{v\in\OutMarks \;\middle|\; \AncEvent{v}} = \frac{q_v}{Z_v}.
    \]
    Moreover, conditioned on $\AncEvent{v}$ and $v\notin\OutMarks$ (which implies $\AncEvent{w}$ for every $w\in\ch{v}$), the child-subtree restrictions $\SET{\OutMarks\cap\Subtree{w}}_{w\in\ch{v}}$ are mutually independent, with each $\OutMarks\cap\Subtree{w}$ distributed according to~(1) on $\Subtree{w}$.
\end{enumerate}
\end{lemma}

Before proving Lemma~\ref{lem:subtree-sampling}, we show how it yields our exact three-pass sampler (Algorithm~\ref{alg:boundary-sampling}) and verify its correctness and $O(\card{\Tree})$ complexity.

\begin{algorithm}[t]
    \caption{Exact three-pass boundary sampling on a tree}
    \label{alg:boundary-sampling}
    \begin{algorithmic}[1]
        \State \textbf{Input:} Tree $\Tree$ with counts $\{\freq{v}\}_{v\in\Tree}$, threshold $\tau\ge 0$, privacy parameter $\eps>0$.
        \State \textbf{Pass 1 (Bottom-up partition functions):}
        \For{each node $v\in\Tree$ in postorder}
            \State $q_v \gets \exp\bigl(-\frac{\eps}{2}\abs{\freq{v}-\tau}\bigr)$ and $Z_v \gets q_v + \prod_{w\in\ch{v}} Z_w$ \quad (empty product $=1$).
        \EndFor
        \State \textbf{Pass 2 (Top-down antichain sampling):}
        \State Initialize queue $Q\gets\{\Root\}$, visited set $\cV\gets\emptyset$, and $\OutMarks\gets\emptyset$.
        \While{$Q$ is nonempty}
            \State Pop a node $v$ from $Q$ and add $v$ to $\cV$.
            \State With probability $q_v/Z_v$, add $v$ to $\OutMarks$ (and terminate this branch);
            \State \textbf{otherwise}, push every child $w\in\ch{v}$ onto $Q$.
        \EndWhile
        \State \textbf{Pass 3 (Bottom-up subtree reconstruction):}
        \State Initialize $\OutHeavyTree\gets\emptyset$.
        \For{each visited node $v\in\cV$ in postorder}
            \If{$v\in\OutMarks$ and $\freq{v}<\tau$}
                \State Add $v$ to $\OutHeavyTree$.
            \ElsIf{$v\notin\OutMarks$ and $\bigl(\freq{v}\ge\tau$ \textbf{or} $\ch{v}\cap\OutHeavyTree\neq\emptyset\bigr)$}
                \State Add $v$ to $\OutHeavyTree$.
            \EndIf
        \EndFor
        \State \Return $\OutHeavyTree$.
    \end{algorithmic}
\end{algorithm}

\subsubsection*{Pass~1 (Bottom-up partition functions).}
By Lemma~\ref{lem:subtree-sampling}(2), $Z_v = q_v + \prod_{w\in\ch{v}} Z_w$ depends only on the children of $v$ (with the empty product equal to $1$ at leaves), so a single postorder traversal computes $q_v$ and $Z_v$ exactly at every node $v\in\Tree$.

\subsubsection*{Pass~2 (Top-down antichain sampling).}
Starting from the root $\Root$ (where $\AncEvent{\Root}$ holds trivially), a node $v$ is popped from $Q$ and added to $\cV$ if and only if no strict ancestor of $v$ was selected into $\OutMarks$---precisely the event $\AncEvent{v}$.
At each such $v$, Lemma~\ref{lem:subtree-sampling}(2) gives $\Prob{v\in\OutMarks \mid \AncEvent{v}} = q_v/Z_v$; if $v$ is selected, the antichain property forces $\OutMarks\cap\Subtree{v}=\{v\}$, so terminating the branch below $v$ is exact.
Otherwise ($v\notin\OutMarks$), Lemma~\ref{lem:subtree-sampling}(2) guarantees that the child restrictions $\SET{\OutMarks\cap\Subtree{w}}_{w\in\ch{v}}$ are mutually independent and each follows the exact same conditional law of Lemma~\ref{lem:subtree-sampling}(1) on $\Subtree{w}$ given $\AncEvent{w}$; hence pushing all $w\in\ch{v}$ onto $Q$ and recursing draws $\OutMarks$ from the exact target distribution~\eqref{eq:antichain-sampling-equiv}.

\subsubsection*{Pass~3 (Bottom-up subtree reconstruction).}
Pass~2 already terminates every branch at $\OutMarks$, so no node strictly below $\OutMarks$ (outside $\cV$) belongs to $\OutHeavyTree$.
Pass~3 then extracts $\OutHeavyTree$ from $\cV$ in postorder: at each boundary node $v\in\OutMarks$, it flips the true label---retaining $v$ (as a leaf) if $\freq{v}<\tau$ and excluding $v$ if $\freq{v}\ge\tau$---while at each $v\in\cV\setminus\OutMarks$, it retains $v$ whenever $\freq{v}\ge\tau$ or some child of $v$ already lies in $\OutHeavyTree$ (enforcing ancestor-closure).
Consequently, $\OutHeavyTree\in\CandFamily$ is ancestor-closed, its misclassified inner-boundary leaves are precisely $\{v\in\OutMarks:\freq{v}<\tau\}$, and its misclassified outer-boundary nodes are precisely $\{v\in\OutMarks:\freq{v}\ge\tau\}$.
Thus $\Marks{\OutHeavyTree}=\OutMarks$.

\subsubsection*{Complexity.}
Each node and edge of $\Tree$ is processed $O(1)$ times across the three passes, so Algorithm~\ref{alg:boundary-sampling} runs in $O(\card{\Tree})$ time and space (using standard log-sum-exp arithmetic on $\ln Z_v$ to avoid numerical overflow or underflow).

\begin{proof}[Proof of Lemma~\ref{lem:subtree-sampling}]
By Equations~\eqref{eq:antichain-sampling-equiv} and~\eqref{eq:weight-factorization}, $\Prob{\OutMarks=M}=\bigl(\prod_{u\in M}q_u\bigr)/Z_{\Root}$ for every $M\in\AntichainFamily$.
Fix any exterior antichain $M_{\mathrm{ext}}\subseteq\Tree\setminus\Subtree{v}$ compatible with $\AncEvent{v}$ (containing no strict ancestor of $v$).
Since no element of $M_{\mathrm{ext}}$ is comparable to any node in $\Subtree{v}$, a subset $A\subseteq\Subtree{v}$ satisfies $M_{\mathrm{ext}}\cup A\in\AntichainFamily$ if and only if $A\in\AntichainFamily[v]$, in which case its unnormalized weight factors as $\bigl(\prod_{u\in M_{\mathrm{ext}}}q_u\bigr)\bigl(\prod_{u\in A}q_u\bigr)$.
Normalizing over all $A\in\AntichainFamily[v]$ cancels the positive factor $\prod_{u\in M_{\mathrm{ext}}}q_u$, giving
\[
    \Prob{\OutMarks\cap\Subtree{v}=A \;\middle|\; \OutMarks\setminus\Subtree{v}=M_{\mathrm{ext}}}
    = \frac{1}{Z_v}\prod_{u\in A} q_u .
\]
Since the right-hand side does not depend on $M_{\mathrm{ext}}$, part~(1) follows.

For part~(2), the only antichain in $\AntichainFamily[v]$ containing $v$ is $\{v\}$, which has weight $q_v$.
Because the child subtrees $\SET{\Subtree{w}}_{w\in\ch{v}}$ are pairwise incomparable, an antichain $A\in\AntichainFamily[v]$ not containing $v$ is formed precisely by choosing an independent antichain $A_w\in\AntichainFamily[w]$ for each $w\in\ch{v}$, with weight $\prod_{w\in\ch{v}}\prod_{u\in A_w}q_u$.
Summing over all $A\in\AntichainFamily[v]$ gives $Z_v = q_v + \prod_{w\in\ch{v}} Z_w$.
Applying part~(1) to $A=\{v\}$ yields $\Prob{v\in\OutMarks\mid\AncEvent{v}}=q_v/Z_v$, and conditioning further on $v\notin\OutMarks$ gives, for any $A_w\in\AntichainFamily[w]$ ($w\in\ch{v}$),
\[
    \Prob{\OutMarks\cap\Subtree{w}=A_w\ \forall w\in\ch{v} \;\middle|\; \AncEvent{v},\, v\notin\OutMarks}
    = \frac{\prod_{w\in\ch{v}}\prod_{u\in A_w} q_u}{Z_v - q_v}
    = \prod_{w\in\ch{v}} \PAREN{\frac{1}{Z_w}\prod_{u\in A_w} q_u},
\]
establishing conditional independence across children with the claimed marginal laws.
\end{proof}

\subsection{Marginal probability bound and classification error}
\label{subsec:boundary-utility}

Applying the standard exponential-mechanism utility bound (Lemma~\ref{lem:exponential-mechanism}) directly over $\CandFamily$ yields error $\frac{2}{\eps}\ln\frac{\card{\CandFamily}}{\beta}$, which can be as large as $\Omega(\card{\Tree}/\eps)$ when $\card{\CandFamily}=2^{\Theta(\card{\Tree})}$ (e.g., when $\Tree=\FullTrie$).
In our antichain representation, every classification error of $\OutHeavyTree$ is witnessed by a node in $\OutMarks$; thus it suffices to bound the marginal probability $\Prob{v\in\OutMarks}$ for each $v\in\Tree$ and take a union bound over the $\card{\Tree}$ nodes.

Recall from Section~\ref{subsec:boundary-sampling-alg} that each node $v\in\Tree$ has weight $q_v = e^{-\eps\abs{\freq{v}-\tau}/2}$ and subtree partition function $Z_v = \sum_{A\in\AntichainFamily[v]}\prod_{u\in A} q_u$ (over antichains in the subtree rooted at $v$).
Because the empty antichain $\emptyset\in\AntichainFamily[v]$ contributes $1$ to $Z_v$, we have $Z_v\ge 1$ for every $v\in\Tree$; combined with Lemma~\ref{lem:subtree-sampling}(2), this immediately gives $\Prob{v\in\OutMarks}\le q_v$ without requiring the global normalizing constant $Z_{\Root}$.

\begin{lemma}[Marginal probability bound and classification accuracy]
\label{lem:marginal-error-reduction}
The misclassified boundary $\OutMarks=\Marks{\OutHeavyTree}$ satisfies
\begin{equation}\label{eq:marginal-mark-bound}
    \Prob{v\in\OutMarks}
    \le q_v
    = e^{-\eps\abs{\freq{v}-\tau}/2}
    \qquad
    \text{for every } v\in\Tree.
\end{equation}
Consequently, for every $\beta\in(0,1)$ and $\alpha_\beta=\frac{2}{\eps}\ln\frac{\card{\Tree}}{\beta}$,
\[
    \Prob{\HeavyTree{\tau+\alpha_\beta}\subseteq\OutHeavyTree\subseteq\HeavyTree{\tau-\alpha_\beta}}
    \ge 1-\beta.
\]
\end{lemma}

\begin{proof}[Proof of Lemma~\ref{lem:marginal-error-reduction}]
Since $v\in\OutMarks$ requires that no strict ancestor of $v$ belongs to $\OutMarks$ (the event $\AncEvent{v}$) and $Z_v\ge 1$, Lemma~\ref{lem:subtree-sampling}(2) gives
\[
    \Prob{v\in\OutMarks}
    = \Prob{\AncEvent{v}}\,\Prob{v\in\OutMarks \;\middle|\; \AncEvent{v}}
    = \Prob{\AncEvent{v}}\,\frac{q_v}{Z_v}
    \le q_v
    = e^{-\eps\abs{\freq{v}-\tau}/2},
\]
establishing Equation~\eqref{eq:marginal-mark-bound}.

For the accuracy bound, set $\alpha=\alpha_\beta>0$ and define the set of nodes outside the allowed margin,
\[
    B_\alpha
    \doteq
    \SET{v\in\Tree:\freq{v}\ge\tau+\alpha}
    \cup
    \SET{v\in\Tree:\freq{v}<\tau-\alpha}.
\]
The two-sided inclusion $\HeavyTree{\tau+\alpha}\subseteq\OutHeavyTree\subseteq\HeavyTree{\tau-\alpha}$ fails only if $\OutMarks\cap B_\alpha\neq\emptyset$: by path monotonicity, if $\OutHeavyTree$ omits a node $x$ with $\freq{x}\ge\tau+\alpha$, then the first excluded node $v\in\OutBound{\OutHeavyTree}$ on the path from $\Root$ to $x$ satisfies $\freq{v}\ge\freq{x}\ge\tau+\alpha>\tau$, whereas if $\OutHeavyTree$ retains a node $x$ with $\freq{x}<\tau-\alpha$, then any leaf $v\in\InBound{\OutHeavyTree}$ reachable from $x$ inside $\OutHeavyTree$ satisfies $\freq{v}\le\freq{x}<\tau-\alpha<\tau$; in either case $v\in\OutMarks\cap B_\alpha$.
Since every $v\in B_\alpha$ satisfies $\abs{\freq{v}-\tau}\ge\alpha$, a union bound over $B_\alpha$ using Equation~\eqref{eq:marginal-mark-bound} shows that the inclusion fails with probability at most
\[
    \Prob{\OutMarks\cap B_\alpha\neq\emptyset}
    \le \sum_{v\in B_\alpha}\Prob{v\in\OutMarks}
    \le \card{\Tree}e^{-\eps\alpha/2}
    = \beta. \qedhere
\]
\end{proof}

\begin{proof}[Proof of Theorem~\ref{thm:boundary-sampling}]
By Lemma~\ref{lem:boundary-loss-sensitivity}, the boundary loss $\Loss[\DataSet]{\CandTree}$ has global sensitivity at most $1$, so sampling from Equation~\eqref{eq:boundary-sampling-dist} is $\eps$-DP by Lemma~\ref{lem:exponential-mechanism}.
fAs established in Section~\ref{subsec:boundary-sampling-alg}, Algorithm~\ref{alg:boundary-sampling} draws $\OutHeavyTree$ from the exact distribution~\eqref{eq:boundary-sampling-dist} in $O(\card{\Tree})$ time and space.
Finally, the simultaneous two-sided classification accuracy bound follows directly from Lemma~\ref{lem:marginal-error-reduction}.
\end{proof}

\section{Private Top-Down Trie Exploration}
\label{sec:algorithm}

In Section~\ref{sec:boundary-sampling}, we showed that \TreeEM achieves the optimal two-sided error on any fixed ancestor-closed subtree $\Tree\subseteq\FullTrie$ in $O(\card{\Tree})$ time, but invoking it directly on the full binary trie $\FullTrie$ takes $O(n+d)$ time and space---prohibitive when $d=2^\length$ is large.
In this section, we address this computational bottleneck with a pure-DP top-down exploration mechanism (Algorithm~\ref{alg:private-trie-exploration}) that outputs an ancestor-closed candidate subtree $\OutTree\subseteq\FullTrie$ without scanning all of $\FullTrie$.
Rather than filtering out every infrequent prefix on the fly, Algorithm~\ref{alg:private-trie-exploration} retains all sufficiently frequent prefixes while keeping the total \emph{number} of false positives small, running in $O(\card{\FullHeavyTree{\tau}}+1) \subseteq O(n\length)$ expected time (for $\tau>0$).
Algorithm~\ref{alg:private-trie-exploration} does not achieve the desired error bound by itself, because false positives can have a large error.
In Section~\ref{sec:two-stage}, running \TreeEM on $\OutTree$ removes the remaining false positives to recover optimal two-sided accuracy, reducing the expected running time from $O(n+d)$ to $O(n\length)$.
Theorem~\ref{thm:private-trie-exploration-guarantees} summarizes the privacy, accuracy, and complexity guarantees of Algorithm~\ref{alg:private-trie-exploration}.

\begin{theorem}[Privacy and utility of top-down exploration]
\label{thm:private-trie-exploration-guarantees}
For any $\eps > 0$ and $\tau \ge 0$, Algorithm~\ref{alg:private-trie-exploration} outputs an ancestor-closed subtree $\OutTree\subseteq\FullTrie$ satisfying:
\begin{enumerate}[label=$\circ$,leftmargin=5mm]
    \item \textbf{Privacy.}
    Algorithm~\ref{alg:private-trie-exploration} is purely $6\eps$-DP under add/remove adjacency.

    \item \textbf{One-sided accuracy.}
    For every $\beta \in (0,1)$, setting $\alpha_\beta = \frac{\length}{\eps} + \frac{1}{\eps}\ln\frac{2d-1}{\beta}$,
    \[
        \Prob{\FullHeavyTree{\tau+\alpha_\beta}\subseteq\OutTree}
        \ge 1-\beta .
    \]

    \item \textbf{Output size and complexity.}
    Algorithm~\ref{alg:private-trie-exploration} visits at most $2\card{\OutTree}+1$ nodes and runs in $O(\card{\OutTree}+1)$ time and space, where $\card{\OutTree}$ satisfies $\E{\card{\OutTree}} = O(\card{\FullHeavyTree{\tau}}+1)$ and, for every $\gamma \in (0,1)$,
    \[
        \Prob{\card{\OutTree} = O\PAREN{\card{\FullHeavyTree{\tau}} + \ln \frac{1}{\gamma}}}
        \ge 1-\gamma .
    \]
\end{enumerate}
\end{theorem}

\subsubsection*{\bf Roadmap.}
Section~\ref{subsec:exploration-algorithm} presents Algorithm~\ref{alg:private-trie-exploration} and the motivation behind its design; Section~\ref{subsec:exploration-privacy} establishes the $6\eps$-DP guarantee; and Section~\ref{subsec:exploration-utility} proves the one-sided accuracy and output-size bounds.

\subsection{Algorithm design}
\label{subsec:exploration-algorithm}

\begin{algorithm}[t]
    \caption{Private top-down trie exploration}
    \label{alg:private-trie-exploration}
    \begin{algorithmic}[1]
        \State \textbf{Input:} Public binary trie $\FullTrie$ with root $\Root$, threshold $\tau\ge 0$, privacy parameter $\eps>0$.
        \State Initialize $\OutTree \gets \emptyset$ and queue $Q \gets \{\Root\}$.
        \While{$Q$ is nonempty}
            \State Pop a node $v$ from $Q$.
            \State $\hat{s}(v) \gets s_{\DataSet}(v) + \LapNoise{1 / \eps}$, where $s_{\DataSet}(v)=\max\SET{\freq[\DataSet]{v}-\depth(v)/\eps,\,\tau-1/\eps}$.
            \If{$\hat{s}(v) \ge \tau$}
                \State Add $v$ to $\OutTree$, and push every child of $v$ in $\FullTrie$ (if any) into $Q$.
            \EndIf
        \EndWhile
        \State \Return $\OutTree$.
    \end{algorithmic}
\end{algorithm}

\paragraph{From SVT to fixed-threshold tree exploration.}
To identify frequent nodes without visiting the entire trie, a natural approach inspired by the Sparse Vector Technique (SVT)~\citep{DBLP:conf/stoc/DworkNRRV09,DBLP:journals/fttcs/DworkR14} is to traverse $\FullTrie$ top-down from $\Root$, adding Laplace noise to each visited node's score and expanding its children only if the noisy score exceeds the threshold $\tau$.
Unlike standard SVT---which adds a shared noise variable to the threshold $\tau$ and halts after a small fixed budget of above-threshold outputs---our exploration must output an entire subtree of above-threshold nodes while halting along its outer boundary.
We therefore depart from standard SVT by comparing each visited node's noisy score against a \emph{fixed} public threshold $\tau$ using independent noise $\LapNoise{1/\eps}$ at every node.
Because there is no shared threshold noise, the node tests are mutually independent; consequently, for neighboring datasets $\DataSet,\DataSet'$ that differ by a single record along a root-to-leaf path $\Path$, all test probabilities outside $\Path$ are identical and cancel in the likelihood ratio, reducing the privacy analysis to a sequence of independent threshold tests along the single path $\Path$.

\paragraph{Depth penalty for above-threshold decay.}
Along $\Path$, testing raw frequencies $\freq[\DataSet]{v}$ directly against $\tau$ would still incur $\Theta(\length\eps)$ privacy loss when many nodes on $\Path$ have counts near $\tau$.
The key observation is that when a node's score lies well above $\tau$, the node passes the noisy threshold test with probability close to $1$ on both neighboring datasets, so testing it incurs a privacy loss much smaller than $\eps$.
Indeed, one can prove that \emph{if a sequence of scores above $\tau$ decreases by at least $1/\eps$ per step, the total privacy loss across all tests sums to $O(\eps)$ regardless of the path length $\length$} (Lemma~\ref{lem:laplace-one-step-tail}).
Because raw frequencies $\freq[\DataSet]{v}$ are nonincreasing down $\Path$ but need not strictly decrease, our first modification subtracts a linear depth penalty to define the \emph{adjusted frequency}
\[
    a_{\DataSet}(v)
    \doteq
    \freq[\DataSet]{v} - \frac{\depth(v)}{\eps},
\]
which is guaranteed to decrease by at least $1/\eps$ per level along every root-to-leaf path.

\paragraph{Score truncation and subcritical branching below $\tau$.}
This decay property holds only above $\tau$: once $a_{\DataSet}(v)$ drops below $\tau$, any visited node whose score differs by $1$ on neighboring datasets incurs $\Theta(\eps)$ privacy loss.
To prevent privacy loss from accumulating after $a_{\DataSet}(v)$ falls below $\tau$, our second modification truncates the adjusted frequency at $\tau-1/\eps$ to define the \emph{truncated score}
\[
    s_{\DataSet}(v)
    \doteq
    \max\SET{a_{\DataSet}(v),\,\tau-\frac{1}{\eps}} .
\]
Because $a_{\DataSet}(v)$ decreases by at least $1/\eps$ per level, fewer than $\eps+2$ nodes along $\Path$ can lie in the transition region where $s_{\DataSet}(v)$ differs between neighboring datasets and at least one of them is below $\tau$, and truncation bounds each node's privacy loss by $\min\{\eps,\ln(2e)\}$, keeping their combined privacy loss $O(\eps)$; all deeper nodes are truncated to the same constant $\tau-1/\eps$ on both datasets and therefore incur zero privacy loss.

Truncating scores at $\tau-1/\eps$ rather than $-\infty$ means that any visited node with $s_{\DataSet}(v)=\tau-1/\eps$ still passes the noisy test $\hat{s}(v)=s_{\DataSet}(v)+\LapNoise{1/\eps}\ge\tau$ independently with constant probability $p_0=\Prob{\LapNoise{1/\eps}\ge 1/\eps}=\frac{1}{2e}$, triggering tests on its two children in $\FullTrie$.
Because the expected number of passing children is $2p_0=\frac{1}{e}<1$, this exploration below $\tau$ is dominated by a subcritical Galton--Watson process~\citep{durrett2021dynamics} (Definition~\ref{def:galton-watson} in Appendix~\ref{app:prob-ineqs}) and dies out in $O(1)$ expected size.
Algorithm~\ref{alg:private-trie-exploration} summarizes the resulting procedure.

\paragraph{Comparison with PrivTree.}
The depth-penalized, truncated split rule of Algorithm~\ref{alg:private-trie-exploration} is directly inspired by PrivTree~\citep{DBLP:conf/sigmod/ZhangXX16}, which uses the score $\max\{\freq[\DataSet]{v}-b\,\depth(v),\,\tau-b\} + \LapNoise{\lambda}$; under this rule, each visited node at the truncation floor $\tau-b$ passes and expands its children independently with probability $p = \tfrac{1}{2}e^{-b/\lambda}$.
To solve our two-sided problem using PrivTree alone, preventing all low-count false positives with probability $1-\beta$ requires choosing $(b,\lambda)$ so that $p = O(\beta / \min\{d, n+1\})$, which raises the penalty to $b = \Theta(\tfrac{1}{\eps}(\min\{\length,\ln(n+1)\}+\ln\tfrac{1}{\beta}))$ and inflates the cumulative depth bias to $\Theta(\length b)$ (see Appendix~\ref{app:baseline-privtree} for details).
Because our two-stage framework delegates false-positive elimination to \TreeEM (Section~\ref{sec:two-stage}), Algorithm~\ref{alg:private-trie-exploration} only needs the resulting branching process to stay subcritical ($2p < 1$); it therefore fixes the constant-ratio parameters $b = \lambda = 1/\eps$, capping the cumulative depth bias at $\length/\eps$ while keeping false-positive branches to $O(1)$ expected size.

\subsection{Privacy analysis}
\label{subsec:exploration-privacy}

Consider neighboring datasets $\DataSet$ and $\DataSet'$, where $\DataSet$ is obtained from $\DataSet'$ by adding a single element $x\in\DataDomain$, and let $\Path$ denote the root-to-leaf path of $x$ in $\FullTrie$.
For every node $v\in\Path$, $\freq[\DataSet]{v}=\freq[\DataSet']{v}+1$ and hence
\[
    0 \le s_{\DataSet}(v) - s_{\DataSet'}(v) \le 1,
\]
whereas for every node $v\notin\Path$, $\freq[\DataSet]{v}=\freq[\DataSet']{v}$ and $s_{\DataSet}(v)=s_{\DataSet'}(v)$.
Fix any ancestor-closed candidate subtree $\Tree\subseteq\FullTrie$.
To prove $6\eps$-DP, we bound both the forward and reverse log-likelihood ratios:
\begin{equation}\label{eq:exploration-log-ratios}
    \ln\frac{\Prob{\OutTree(\DataSet)=\Tree}}{\Prob{\OutTree(\DataSet')=\Tree}}
    \qquad\text{and}\qquad
    \ln\frac{\Prob{\OutTree(\DataSet')=\Tree}}{\Prob{\OutTree(\DataSet)=\Tree}} .
\end{equation}

Recall from Section~\ref{subsec:boundary-loss} that the outer boundary $\OutBound{\Tree}$ consists of all nodes in $\FullTrie\setminus\Tree$ whose parent lies in $\Tree$ (with $\OutBound{\emptyset}=\{\Root\}$), which is precisely the set of nodes that are visited and fail their noisy test when the output is $\Tree$.
For each node $v\in\FullTrie$, write
\[
    q_{\DataSet}(v)
    \doteq
    \Prob{\LapNoise{1/\eps} + s_{\DataSet}(v) \ge \tau}
\]
(and similarly $q_{\DataSet'}(v)$ for $\DataSet'$).
Because the Laplace noises are independent across nodes, the probability of outputting $\Tree$ on input $\DataSet$ factors as
\begin{equation}\label{eq:exploration-output-prob}
    \Prob{\OutTree(\DataSet)=\Tree}
    =
    \prod_{v \in \Tree} q_{\DataSet}(v)
    \cdot
    \prod_{v \in \OutBound{\Tree}} \paren{1 - q_{\DataSet}(v)} ,
\end{equation}
and analogously for $\Prob{\OutTree(\DataSet')=\Tree}$.
When substituting Equation~\eqref{eq:exploration-output-prob} into the log-likelihood ratios~\eqref{eq:exploration-log-ratios}, all factors at nodes $v\notin\Path$ cancel, and the remaining factors along $\Path$ partition into three categories:
\begin{enumerate}[label=(\arabic*),leftmargin=7mm]
    \item \emph{Failed outer-boundary nodes:} $v\in\OutBound{\Tree}\cap\Path$.
    \item \emph{Below-threshold passing nodes:} $v\in\Tree\cap\Path$ with $s_{\DataSet'}(v)<\tau$.
    \item \emph{Above-threshold passing nodes:} $v\in\Tree\cap\Path$ with $s_{\DataSet'}(v)\ge\tau$.
\end{enumerate}

For every node $v\in\Path$, since $s_{\DataSet'}(v) \le s_{\DataSet}(v) \le s_{\DataSet'}(v) + 1$ and the noise is $\LapNoise{1/\eps}$, we have $q_{\DataSet'}(v) \le q_{\DataSet}(v)$ (and hence $1 - q_{\DataSet}(v) \le 1 - q_{\DataSet'}(v)$), with single-node log-ratios bounded by
\begin{equation}\label{eq:single-node-log-ratios}
    0 \le \ln\frac{q_{\DataSet}(v)}{q_{\DataSet'}(v)} \le \eps
    \qquad\text{and}\qquad
    0 \le \ln\frac{1 - q_{\DataSet'}(v)}{1 - q_{\DataSet}(v)} \le \eps .
\end{equation}
We now bound the contribution of each category to the forward and reverse log-ratios in Equation~\eqref{eq:exploration-log-ratios} from simplest to hardest.

\paragraph{Category (1): Failed outer-boundary nodes ($v\in\OutBound{\Tree}\cap\Path$).}
Because $\Tree$ is ancestor-closed, only the first node along $\Path$ outside $\Tree$ has its parent in $\Tree$ (or is $\Root$ when $\Tree=\emptyset$), so $\OutBound{\Tree}\cap\Path$ contains at most one node.
By Equation~\eqref{eq:single-node-log-ratios}, this failed node contributes $\ln\frac{1-q_{\DataSet}(v)}{1-q_{\DataSet'}(v)} \le 0$ to the forward log-ratio and $\ln\frac{1-q_{\DataSet'}(v)}{1-q_{\DataSet}(v)} \le \eps$ to the reverse log-ratio.

\paragraph{Category (2): Below-threshold passing nodes ($v\in\Tree\cap\Path$ with $s_{\DataSet'}(v)<\tau$).}
By Equation~\eqref{eq:single-node-log-ratios}, every passing node contributes $\ln\frac{q_{\DataSet'}(v)}{q_{\DataSet}(v)} \le 0$ to the reverse log-ratio.
In the forward log-ratio, a node with $s_{\DataSet'}(v)<\tau$ has $\ln\frac{q_{\DataSet}(v)}{q_{\DataSet'}(v)}>0$ only when $s_{\DataSet}(v)>s_{\DataSet'}(v)$; since $a_{\DataSet}(v)=a_{\DataSet'}(v)+1$ along $\Path$ and scores are truncated at $\tau-1/\eps$, this occurs only when
\[
    \tau - \frac{1}{\eps} - 1
    <
    a_{\DataSet'}(v)
    <
    \tau .
\]
Let $m$ be the number of nodes along $\Path$ falling in this open interval.
Since the interval has length $1+1/\eps$ and $a_{\DataSet'}(v)$ decreases by at least $1/\eps$ per level down $\Path$, we have $(m-1)/\eps < 1+1/\eps$, and hence $m < \eps+2$.
For every such node $v$, truncation guarantees $s_{\DataSet'}(v)\ge\tau-1/\eps$, so $q_{\DataSet'}(v)\ge\Prob{\LapNoise{1/\eps}\ge 1/\eps}=\frac{1}{2e}$ and therefore $\ln\frac{q_{\DataSet}(v)}{q_{\DataSet'}(v)}\le\ln(2e)=1+\ln 2$ (as $q_{\DataSet}(v)\le 1$).
Combining this with Equation~\eqref{eq:single-node-log-ratios}, each node contributes at most $\min\{\eps,\,1+\ln 2\}$ to the forward log-ratio, for a total contribution of at most
\[
    m\min\{\eps,\,1+\ln 2\}
    <
    (\eps+2)\min\{\eps,\,1+\ln 2\}
    \le
    \eps(1+\ln 2) + 2\eps
    =
    (3+\ln 2)\eps .
\]

\paragraph{Category (3): Above-threshold passing nodes ($v\in\Tree\cap\Path$ with $s_{\DataSet'}(v)\ge\tau$).}
As passing nodes, these also contribute $\ln\frac{q_{\DataSet'}(v)}{q_{\DataSet}(v)} \le 0$ to the reverse log-ratio.
In the forward log-ratio, every such node satisfies $s_{\DataSet'}(v)=a_{\DataSet'}(v)\ge\tau$ and $s_{\DataSet}(v)=s_{\DataSet'}(v)+1$.
Because $a_{\DataSet'}(v)$ decreases by at least $1/\eps$ at each step down $\Path$, the following lemma shows that their total contribution to the forward log-ratio is at most $\frac{\eps}{1-e^{-1}}$ (a generalization to summable sublinear offsets is given in Appendix~\ref{app:summable-laplace-shift}).

\begin{lemma}
\label{lem:laplace-one-step-tail}
Let $\eps > 0$, $\tau \ge 0$, and let $v_1, \dots, v_m \ge \tau$ be a sequence of scores above $\tau$ that decreases by at least $1/\eps$ per step (i.e., $v_k - v_{k+1} \ge 1/\eps$ for all $1 \le k < m$).
Then
\[
    \sum_{k=1}^{m}
    \ln \frac{
        \Prob{ \LapNoise{1 / \eps} + v_k + 1 \ge \tau}
    }{
        \Prob{ \LapNoise{1 / \eps} + v_k \ge \tau}
    }
    \le
    \frac{\eps}{1 - e^{-1}} .
\]
\end{lemma}

\begin{proof}[Proof of Lemma~\ref{lem:laplace-one-step-tail}]
We first bound a single term for any $v \ge \tau$.
Let $Z \sim \LapNoise{1 / \eps}$.
Since $v \ge \tau$, we have $\tau - v \le 0$, and for every $a \le 0$ the Laplace CDF gives $\Prob{Z \ge a} = 1 - \frac{1}{2} e^{\eps a}$.
Therefore,
\begin{align}
    \ln \frac{
        \Prob{ \LapNoise{1 / \eps} + v + 1 \ge \tau}
    }{
        \Prob{ \LapNoise{1 / \eps} + v \ge \tau}
    }
    &=
    \ln \frac{
        1 - \frac{1}{2} e^{\eps(\tau - v - 1)}
    }{
        1 - \frac{1}{2} e^{\eps(\tau - v)}
    }
    =
    \ln \PAREN{
        1
        +
        \frac{1}{2} e^{-\eps(v - \tau)}
        \cdot
        \frac{
            1 - e^{-\eps}
        }{
            1 - \frac{1}{2} e^{-\eps(v - \tau)}
        }
    } \notag \\
    &\le
    \frac{1}{2} e^{-\eps(v - \tau)}
    \cdot
    \frac{
        1 - e^{-\eps}
    }{
        1 - \frac{1}{2} e^{-\eps(v - \tau)}
    }
    \le
    \paren{1 - e^{-\eps}} e^{-\eps(v - \tau)}
    \le
    \eps e^{-\eps(v - \tau)} ,
    \label{eq:laplace-one-step-tail}
\end{align}
where the three inequalities use $\ln(1+x)\le x$, $1-\frac{1}{2}e^{-\eps(v-\tau)}\ge\frac{1}{2}$, and $1-e^{-\eps}\le\eps$.

Since $v_m \ge \tau$ and $v_k - v_{k+1} \ge 1/\eps$ for each $1 \le k < m$, we have $v_k - \tau \ge (m - k)/\eps$ for every $k \in [m]$.
Applying Equation~\eqref{eq:laplace-one-step-tail} to each $v_k$ and re-indexing $j = m - k$ yields
\[
    \sum_{k=1}^{m}
    \ln \frac{
        \Prob{ \LapNoise{1 / \eps} + v_k + 1 \ge \tau}
    }{
        \Prob{ \LapNoise{1 / \eps} + v_k \ge \tau}
    }
    \le
    \sum_{k=1}^{m} \eps e^{-\eps(v_k - \tau)}
    \le
    \sum_{j=0}^{m-1} \eps e^{-j}
    \le
    \frac{\eps}{1 - e^{-1}} . \qedhere
\]
\end{proof}

Applying Lemma~\ref{lem:laplace-one-step-tail} to the sequence of nodes $v\in\Tree\cap\Path$ with $s_{\DataSet'}(v)\ge\tau$ (ordered from shallowest to deepest along $\Path$) immediately gives
\[
    \sum_{v \in \Tree \cap \Path :\, s_{\DataSet'}(v) \ge \tau}
    \ln\frac{q_{\DataSet}(v)}{q_{\DataSet'}(v)}
    \le
    \frac{\eps}{1-e^{-1}} .
\]

\paragraph{Combining the three categories.}
Summing the contributions of Categories~(1)--(3) along $\Path$, the forward and reverse log-likelihood ratios in Equation~\eqref{eq:exploration-log-ratios} are bounded by $(3+\ln 2)\eps + \frac{\eps}{1-e^{-1}} < 6\eps$ and $\eps < 6\eps$, respectively, which completes the proof of $6\eps$-DP.

\subsection{Utility analysis}
\label{subsec:exploration-utility}

We now fix the dataset $\DataSet$ (omitting the subscript to write $a(v)=a_{\DataSet}(v)$ and $s(v)=s_{\DataSet}(v)$) and establish the one-sided accuracy guarantee and output-size bounds of Theorem~\ref{thm:private-trie-exploration-guarantees}.

\paragraph{One-sided accuracy (no false negatives).}
Fix $\beta\in(0,1)$ and define $\Delta_\beta \doteq \frac{1}{\eps}\ln\frac{2d-1}{\beta} > 0$, so that $\alpha_\beta = \frac{\length}{\eps} + \Delta_\beta$.
For every node $v\in\FullHeavyTree{\tau+\alpha_\beta}$, since $\freq{v}\ge\tau+\frac{\length}{\eps}+\Delta_\beta$ and $\depth(v)\le\length$, its truncated score satisfies $s(v)\ge a(v)\ge\tau+\Delta_\beta$.
Hence, if $v$ is tested by Algorithm~\ref{alg:private-trie-exploration}, the probability that it fails its noisy test $\hat{s}(v)=s(v)+\LapNoise{1/\eps}\ge\tau$ is at most
\[
    \Prob{\LapNoise{1/\eps} < -\Delta_\beta}
    =
    \frac{1}{2}e^{-\eps\Delta_\beta}
    =
    \frac{\beta}{2(2d-1)}
    \le
    \frac{\beta}{\card{\FullTrie}} .
\]
Because $\FullHeavyTree{\tau+\alpha_\beta}$ is an ancestor-closed subtree containing at most $\card{\FullTrie}=2d-1$ nodes, a union bound over $v\in\FullHeavyTree{\tau+\alpha_\beta}$ ensures that with probability at least $1-\beta$, every node in $\FullHeavyTree{\tau+\alpha_\beta}$ passes its test successively from $\Root$ downward, yielding $\Prob{\FullHeavyTree{\tau+\alpha_\beta}\subseteq\OutTree}\ge 1-\beta$.

\paragraph{Output size and complexity.}
Define the untruncated region
\[
    \Core
    \doteq
    \SET{
        v \in \FullTrie :
        a(v) \ge \tau - \frac{1}{\eps}
    } .
\]
Because $a(v)$ decreases by at least $1/\eps$ per level along every root-to-leaf path, $\Core$ is an ancestor-closed subtree of $\FullTrie$, and every non-root node $v\in\Core$ has parent $u$ satisfying $\freq{u}\ge a(u)\ge a(v)+1/\eps\ge\tau$, so $u\in\FullHeavyTree{\tau}$.
Thus every node in $\Core$ is either $\Root$ or a child of a node in $\FullHeavyTree{\tau}$, which gives
\[
    \card{\Core}
    \le
    2\card{\FullHeavyTree{\tau}} + 1
    =
    O\paren{\card{\FullHeavyTree{\tau}} + 1},
\]
and the outer boundary $\OutBound{\Core}$ has size $\card{\OutBound{\Core}}\le 2\card{\Core}+1 = O\paren{\card{\FullHeavyTree{\tau}}+1}$ (if $\OutBound{\Core}=\emptyset$, no node outside $\Core$ is reached and the bounds are immediate, so assume $\card{\OutBound{\Core}}\ge 1$).

Every node $v\notin\Core$ has truncated score $s(v)=\tau-1/\eps$ and therefore passes its noisy test independently with constant probability
\[
    p_0
    \doteq
    \Prob{\LapNoise{1/\eps} \ge 1/\eps}
    =
    \frac{1}{2e}.
\]
Starting from any boundary node $u\in\OutBound{\Core}$, the exploration below $u$ accepts each existing child of an accepted node independently with probability $p_0$, and is therefore dominated by a subcritical Galton--Watson process~\citep{durrett2021dynamics} (starting from a single node, every node recursively spawns two children, keeping each independently with probability $p_0$; see Definition~\ref{def:galton-watson} in Appendix~\ref{app:prob-ineqs}).
Since the subtrees rooted at distinct $u\in\OutBound{\Core}$ are pairwise disjoint (as $\Core$ is ancestor-closed) with independent noises, $\card{\OutTree\setminus\Core}$ can be bounded by the total accepted size across $\card{\OutBound{\Core}} = O\paren{\card{\FullHeavyTree{\tau}}+1}$ independent such branching explorations.
Applying Lemma~\ref{lem:sum-gw-total-progeny-tail} (with $k=\card{\OutBound{\Core}}$ and $p=p_0=\frac{1}{2e}$) together with $\card{\OutTree}\le\card{\Core}+\card{\OutTree\setminus\Core}$ and $\card{\Core}=O\paren{\card{\FullHeavyTree{\tau}}+1}$ immediately gives, for every $\gamma\in(0,1)$,
\[
    \E{\card{\OutTree}} = O\paren{\card{\FullHeavyTree{\tau}}+1}
    \qquad\text{and}\qquad
    \Prob{\card{\OutTree} = O\PAREN{\card{\FullHeavyTree{\tau}} + \ln\frac{1}{\gamma}}} \ge 1 - \gamma .
\]

\begin{proof}[Proof of Theorem~\ref{thm:private-trie-exploration-guarantees}]
Because a non-root node is pushed into $Q$ only when its parent is added to $\OutTree$, the output $\OutTree\subseteq\FullTrie$ is an ancestor-closed subtree, and every tested node is either $\Root$ or a child of a node in $\OutTree$.
Since $\FullTrie$ is binary, Algorithm~\ref{alg:private-trie-exploration} visits at most $2\card{\OutTree}+1$ nodes and runs in $O(\card{\OutTree}+1)$ time and space.
Pure $6\eps$-DP was established in Section~\ref{subsec:exploration-privacy}, and the one-sided accuracy bound together with the expectation and high-probability bounds on $\card{\OutTree}$ were established above in Section~\ref{subsec:exploration-utility}.
\end{proof}

\section{Two-Stage Private Frequent-Prefix Discovery}
\label{sec:two-stage}

In this section, we combine the pure-DP primitives of Sections~\ref{sec:boundary-sampling} and~\ref{sec:algorithm} into our end-to-end mechanism, \PrunedTreeEM: Stage~(i) runs top-down exploration (Algorithm~\ref{alg:private-trie-exploration}, Section~\ref{sec:algorithm}) to shrink $\FullTrie$ to a compact candidate subtree, and Stage~(ii) runs \TreeEM (Algorithm~\ref{alg:boundary-sampling}, Section~\ref{sec:boundary-sampling}) on that subtree to eliminate low-count false positives.
Theorem~\ref{thm:two-stage-prefix-discovery} summarizes its guarantees.

\begin{theorem}[Two-stage private frequent-prefix discovery]
\label{thm:two-stage-prefix-discovery}
Let $\eps>0$ and $\tau>0$.
Given an input dataset $\DataSet$ on the full binary trie $\FullTrie$ of height $\length=\log_2 d$:
\begin{enumerate}[label=(\roman*),leftmargin=7mm]
    \item Run Algorithm~\ref{alg:private-trie-exploration} on $\FullTrie$ with threshold $\tau$ and privacy parameter $\eps/12$ to obtain an ancestor-closed candidate subtree $\Tree\subseteq\FullTrie$.
    \item If $\Tree=\emptyset$, output $\OutHeavyTree=\emptyset$; otherwise run Algorithm~\ref{alg:boundary-sampling} on $\Tree$ with threshold $\tau$ and privacy parameter $\eps/2$ to output $\OutHeavyTree\subseteq\Tree$.
\end{enumerate}
\PrunedTreeEM is purely $\eps$-DP under add/remove adjacency and runs in $O(n\length)$ expected time and space.
For every $\beta\in(0,1)$, there exists $\alpha = O\bigl(\tfrac{1}{\eps}(\length + \ln\tfrac{1}{\beta})\bigr)$ such that, with probability at least $1-\beta$,
\[
    \FullHeavyTree{\tau + \alpha}
    \ \subseteq\
    \OutHeavyTree
    \ \subseteq\
    \FullHeavyTree{\tau - \alpha} .
\]
\end{theorem}

\begin{proof}[Proof of Theorem~\ref{thm:two-stage-prefix-discovery}]
By Theorem~\ref{thm:private-trie-exploration-guarantees}, Stage~(i) is $(\eps/2)$-DP and runs in $O(\card{\Tree}+1)$ time and space with $\E{\card{\Tree}}=O(\card{\FullHeavyTree{\tau}}+1)$.
Since $\tau>0$ and each of the $n$ records touches $\length+1$ prefixes, indexing the occupied prefixes takes $O(n\length)$ time and space and $\card{\FullHeavyTree{\tau}}\le n(\length+1)$, giving $\E{\card{\Tree}}=O(\card{\FullHeavyTree{\tau}}+1)\subseteq O(n\length)$.
Conditioned on any realization of $\Tree$, Stage~(ii) is $(\eps/2)$-DP and runs in $O(\card{\Tree}+1)$ time and space (trivially if $\Tree=\emptyset$, and by Theorem~\ref{thm:boundary-sampling} otherwise); basic composition (Lemma~\ref{lem:dp-composition}(ii)) therefore yields pure $\eps$-DP, and the total expected time and space is $O(n\length)$.

For accuracy, fix $\beta\in(0,1)$ and set $\alpha \doteq \frac{12}{\eps}(\length + \ln\frac{2(2d-1)}{\beta}) = O(\tfrac{1}{\eps}(\length+\ln\tfrac{1}{\beta}))$ (since $d=2^\length$).
By Theorem~\ref{thm:private-trie-exploration-guarantees} (at privacy parameter $\eps/12$ and failure probability $\beta/2$), $\cE_1 \doteq \{\FullHeavyTree{\tau+\alpha}\subseteq\Tree\}$ holds with probability at least $1-\beta/2$.
Conditioned on $\Tree$, Theorem~\ref{thm:boundary-sampling} at privacy parameter $\eps/2$ and failure probability $\beta/2$ yields error $\frac{4}{\eps}\ln\frac{2\card{\Tree}}{\beta} \le \frac{4}{\eps}\ln\frac{2(2d-1)}{\beta} \le \alpha$ whenever $\Tree\neq\emptyset$ (and trivially $\OutHeavyTree=\emptyset$ when $\Tree=\emptyset$), so $\cE_2 \doteq \{\HeavyTree{\tau+\alpha}\subseteq\OutHeavyTree\subseteq\HeavyTree{\tau-\alpha}\}$ holds with probability at least $1-\beta/2$.
By a union bound, $\cE_1\cap\cE_2$ holds with probability at least $1-\beta$; on this event, since $\cE_1$ and $\Tree\subseteq\FullTrie$ give $\FullHeavyTree{\tau+\alpha}=\HeavyTree{\tau+\alpha}$, we have
\[
    \FullHeavyTree{\tau+\alpha}
    \ =\
    \HeavyTree{\tau+\alpha}
    \ \subseteq\
    \OutHeavyTree
    \ \subseteq\
    \HeavyTree{\tau-\alpha}
    \ \subseteq\
    \FullHeavyTree{\tau-\alpha} . \qedhere
\]
\end{proof}

\section{Extension to General Public Trees}
\label{app:general-trees}

Our framework extends directly from the binary trie to an arbitrary public rooted tree $\FullTrie_{\mathrm{gen}}$ of height $\length_{\mathrm{gen}} \ge 1$ and maximum branching factor $k \ge 2$, where the tree topology is public and the data domain $\DataDomain$ corresponds to its leaves.
Each record in $\DataSet$ maps to a leaf and therefore increments the frequency of every node along its root-to-leaf path by $1$; under add/remove adjacency, the goal is to output an ancestor-closed subtree $\OutTree \subseteq \FullTrie_{\mathrm{gen}}$ satisfying $(\FullTrie_{\mathrm{gen}})_{\ge \tau + \alpha} \subseteq \OutTree \subseteq (\FullTrie_{\mathrm{gen}})_{\ge \tau - \alpha}$ with probability at least $1 - \beta$.

To reduce this problem to the binary trie, we apply a standard \emph{binarization} of $\FullTrie_{\mathrm{gen}}$: for every internal node $u \in \FullTrie_{\mathrm{gen}}$ with $k_u > 2$ children, we replace the $k_u$ edges leaving $u$ by a public balanced binary tree of height $\lceil \log_2 k_u \rceil \le \lceil \log_2 k \rceil$ whose root is $u$ and whose $k_u$ leaves are the original children of $u$.
Assigning each newly created dummy node the sum of frequencies of the original children beneath it preserves every original node's exact frequency and ensures that each record still increments counts by $1$ along a single root-to-leaf path.
The resulting binary tree $\FullTrie_{\mathrm{bin}}$ has height $\length_{\mathrm{bin}} \le \length_{\mathrm{gen}} \lceil \log_2 k \rceil$ and embeds into the full binary trie of height $\length_{\mathrm{bin}}$ (with zero counts on any padded branches).
Running \PrunedTreeEM on $\FullTrie_{\mathrm{bin}}$ to obtain $\OutTree_{\mathrm{bin}}$ and returning $\OutTree = \OutTree_{\mathrm{bin}} \cap \FullTrie_{\mathrm{gen}}$ preserves ancestor-closure and pure $\eps$-DP (by post-processing, Lemma~\ref{lem:dp-composition}(i)); applying Theorem~\ref{thm:two-stage-prefix-discovery} at height $\length_{\mathrm{bin}} = O(\length_{\mathrm{gen}}\log_2 k)$ directly yields the following corollary.

\begin{corollary}[Private classification on general public trees]
\label{cor:general-trees}
For any public rooted tree $\FullTrie_{\mathrm{gen}}$ of height $\length_{\mathrm{gen}} \ge 1$ and maximum branching factor $k \ge 2$, any $\eps > 0$, and any $\tau > 0$, running \PrunedTreeEM on the binarized tree $\FullTrie_{\mathrm{bin}}$ and restricting the output to $\FullTrie_{\mathrm{gen}}$ is purely $\eps$-DP under add/remove adjacency and runs in $O(n \length_{\mathrm{gen}} \log_2 k)$ expected time and space.
Moreover, for every $\beta \in (0,1)$, with probability at least $1 - \beta$, it outputs an ancestor-closed subtree $\OutTree \subseteq \FullTrie_{\mathrm{gen}}$ with simultaneous two-sided error
\[
    \alpha = O\!\left(\tfrac{1}{\eps}\bigl(\length_{\mathrm{gen}}\log_2 k + \ln\tfrac{1}{\beta}\bigr)\right).
\]
\end{corollary}

Notice that binarization also avoids the $O(k)$ per-node branching overhead that direct top-down exploration on a $k$-ary tree would incur upon passing a node, reducing it to $O(\log_2 k)$.
When $\FullTrie_{\mathrm{gen}}$ is a complete $k$-ary tree of height $\length_{\mathrm{gen}}$, the number of leaves is $d = k^{\length_{\mathrm{gen}}}$, so $\log_2 d = \length_{\mathrm{gen}}\log_2 k$ and the error in Corollary~\ref{cor:general-trees} remains asymptotically optimal against the single-level heavy-hitter lower bound $\Omega(\tfrac{1}{\eps}(\log_2 d + \ln\tfrac{1}{\beta}))$~\citep{DBLP:journals/jpc/BalcerV19}.

\section{Related Work}
\label{sec:related-work}

Here we give an overview of the most relevant related work.

\subsubsection*{\bf Private classification and exploration on trees.}
The problem has been studied mainly in the approximate differential privacy setting (($\varepsilon,\delta$)-DP).
\citet{DBLP:conf/icalp/GhaziK0M023} study various problems related to counts on trees including simultaneous classification at a common threshold as a subproblem of private tree counting. They present a mechanism using the Sparse Vector Technique (SVT) and a public upper bound on the root count.
Lumberjack~\citep{DBLP:journals/corr/abs-2605-22756} searches tree levels in an order inspired by binary search so that each record participates in only $O(\log \length)$ threshold tests on a tree of height $\length$, which results in error $O_{\varepsilon,\delta}(\sqrt{\log \length})$. In \Cref{app:baseline-lumberjack} we present a pure DP variant of the algorithm.
Recently, BetweenCut~\citep{DBLP:journals/corr/abs-2610-10075}
improved the dependence on the height parameter to $O_{\eps,\delta}(\log\log\length)$ using a different thresholding testing technique.
By contrast, our work insists on the stricter \emph{pure $\eps$-DP} ($\delta = 0$), where even single-level heavy-hitter discovery requires $\Omega(\tfrac{1}{\eps}(\length + \ln\tfrac{1}{\beta}))$ additive error~\citep{DBLP:journals/jpc/BalcerV19}.

PrivTree~\citep{DBLP:conf/sigmod/ZhangXX16} performs pure-DP top-down hierarchical decomposition using a depth-penalized, truncated Laplace split rule, directly inspiring Algorithm~\ref{alg:private-trie-exploration} (see Section~\ref{subsec:exploration-algorithm} for a detailed comparison of parameter choices).

Closest in technique to our boundary-sampling stage, \citet{DBLP:conf/nips/GhaziK0M22a} also pair antichains with the exponential mechanism~\citep{DBLP:conf/focs/McSherryT07} in their work on private isotonic regression over partially ordered domains (posets).
Whereas their mechanism partitions a general poset according to fitted regression values, \TreeEM (Section~\ref{sec:boundary-sampling}) exploits the tree structure for exact linear-time sampling and tight node-wise marginal error bounds.

\subsubsection*{\bf Histograms and hierarchical heavy hitters.}
At a single depth, prefix counts form a histogram over disjoint bins.
\citet{DBLP:journals/jpc/BalcerV19} study DP histogram release on finite computers, and \citet{DBLP:journals/pacmmod/KerschbaumLW26} give a deterministic linear-time sparse histogram algorithm under replacement adjacency.
Both papers achieve the optimal error rates of $O(\frac{1}{\varepsilon}(h + \ln \frac{1}{\beta}))$.
Across depths, however, a prefix can be frequent even when its count is spread among many individually infrequent leaves.
A different hierarchical objective is the \emph{hierarchical heavy hitters} (HHH) problem of \citet{DBLP:conf/vldb/CormodeKMS03}, studied under approximate differential privacy by \citet{DBLP:journals/corr/abs-2606-13563}, which discounts the count of previously reported descendants when deciding whether an ancestor is considered heavy (so the output need not be ancestor-closed). HHH is a generalization of the standard classification problem.
\citet{DBLP:journals/corr/abs-2606-13563} achieve error $O_{\varepsilon,\delta}(\log h)$ for this problem.

\subsubsection*{\bf Private prefix and substring mining.}
\citet{DBLP:conf/kdd/ChenFDS12} use a private prefix tree to publish transit trajectories, where each record is a sequence of stations, and \citet{DBLP:conf/cikm/BonomiX13} use a private prefix tree both to mine frequent prefixes and to generate substring candidates refined in a second phase.
For patterns that can begin anywhere in a record (known as \emph{frequent substrings}), \citet{DBLP:conf/ccs/ChenAC12} explore variable-length $n$-grams with adaptive privacy-budget allocation, and \citet{DBLP:conf/nips/KimGKY21} extend a candidate only when both its shorter prefix and suffix have been extracted.
More recently, \citet{DBLP:journals/pacmmod/BernardiniBGS25} and \citet{DBLP:journals/corr/abs-2603-09166} focus on establishing theoretical guarantees for frequent-substring mining.
However, it is not clear how to extend these algorithms directly to frequent-prefix discovery: they rely on dyadic search or candidate-set constructions that exploit a combinatorial property specific to substrings---if a substring is frequent, then both its prefixes and suffixes are also frequent substrings---whereas a frequent prefix carries no guarantee that its suffixes are frequent prefixes.

\begin{acks}
\subsubsection*{\bf Funding} The work of Christian Janos Lebeda is supported by the Carlsberg
Foundation, grant CF25-1559.
The work of Hao Wu was supported in part by a William T. Tutte Postdoctoral Fellowship at the University of Waterloo.
\subsubsection*{\bf Use of Generative AI}
The authors used generative AI tools as a writing aid and as a mathematical assistant for exploring and polishing auxiliary calculations and tail bounds (including the Galton--Watson branching-process estimates).
The problem formulation and overall proof strategy are the authors' own work.
All mathematical arguments and claims were carefully checked by the authors, who take full responsibility for the paper.
\end{acks}

\clearpage
\appendix
\section{Additional Preliminaries}
\label{app:prob-ineqs}

\subsection{Standard properties of differential privacy}
\label{app:dp-basics}

\begin{lemma}[Post-processing and basic composition~\citep{DBLP:journals/fttcs/DworkR14}]
\label{lem:dp-composition}
    Pure differential privacy satisfies:
    \begin{enumerate}[label=(\roman*),leftmargin=7mm,itemsep=2pt]
        \item \emph{Post-processing:} If $\cM$ is $\eps$-DP and $g$ is any (possibly randomized) data-independent mapping, then $g \circ \cM$ is $\eps$-DP.
        \item \emph{Basic composition:} If $\cM_1$ is $\eps_1$-DP and, for every output $z_1$ of $\cM_1$, $\cM_2(\cdot, z_1)$ is $\eps_2$-DP, then releasing $(\cM_1(\DataSet), \cM_2(\DataSet, \cM_1(\DataSet)))$ is $(\eps_1 + \eps_2)$-DP.
    \end{enumerate}
\end{lemma}

\begin{lemma}[Laplace mechanism~\citep{DBLP:conf/tcc/DworkMNS06}]
\label{lem:laplace-mechanism}
    Let $q$ be a vector-valued query mapping datasets to $\R^m$ with $\ell_1$-sensitivity $\Delta_1 = \max_{\DataSet \sim \DataSet'} \norm{q(\DataSet) - q(\DataSet')}_1$ over all neighboring datasets $\DataSet \sim \DataSet'$.
    For $\eps > 0$, the mechanism $\cM(\DataSet) = q(\DataSet) + (Z_1, \ldots, Z_m)$, where $Z_1, \ldots, Z_m \stackrel{\text{i.i.d.}}{\sim} \LapNoise{\Delta_1/\eps}$, is purely $\eps$-DP.
\end{lemma}

\begin{lemma}[Thresholded sparse histogram~\citep{DBLP:conf/icdt/CormodePST12,DBLP:journals/pacmmod/KerschbaumLW26}]
\label{lem:sparse-histogram}
    Consider a histogram of $n$ elements over a finite domain $\DataDomain$ of size $d \ge 1$ with bin counts $\{\freq{v}\}_{v \in \DataDomain}$, where adding or removing one element changes a single bin count by $1$.
    Given privacy parameter $\eps > 0$, failure probability $\beta \in (0, 1)$, and threshold $\tau \ge a \doteq \tfrac{1}{\eps}\ln\tfrac{d}{\beta}$, there is an algorithm that outputs the exact set $H \doteq \{v \in \DataDomain : \freq{v} + Z_v \ge \tau\}$ for independent draws $Z_v \sim \LapNoise{1/\eps}$ such that:
    \begin{enumerate}[label=(\roman*),leftmargin=7mm,itemsep=2pt]
        \item \emph{Privacy:} The mechanism is purely $\eps$-DP under add/remove adjacency.
        \item \emph{Accuracy:} With probability at least $1 - \beta$, $\{v \in \DataDomain : \freq{v} \ge \tau + a\} \subseteq H \subseteq \{v \in \DataDomain : \freq{v} \ge \tau - a\}$.
        \item \emph{Complexity:} Given the $n_{\mathrm{occ}}$ positive-count bins and their counts, the algorithm runs in $O(n_{\mathrm{occ}} + 1)$ expected time and outputs at most $\beta/2$ zero-count bins in expectation.
    \end{enumerate}
\end{lemma}

\subsection{Galton--Watson process and total progeny tail}

We recall the standard definition of a Galton--Watson process; see, e.g.,
\citet{durrett2021dynamics}.

\begin{definition}[Galton--Watson process]
\label{def:galton-watson}
    Let $X$ be a nonnegative integer-valued random variable with
    $p_k \doteq \Prob{X=k}$.
    A Galton--Watson process with offspring distribution $X$ is a stochastic process
    $(Z_t)_{t \ge 0}$ over $\Z_{\ge 0}$ with $Z_0=1$ and
    \[
        Z_{t+1}
        \doteq
        \sum_{i=1}^{Z_t} X_{t+1,i},
    \]
    where the random variables $\set{X_{t,i}}_{t,i}$ are independent copies of $X$.
    The quantity $Z_t$ denotes the size of the $t$th generation.
    The total progeny is
    \[
        T
        \doteq
        \sum_{t \ge 0} Z_t .
    \]
    The process is subcritical if $\E{X}<1$.
\end{definition}

\begin{lemma}[Total size of independent binary branching explorations]
\label{lem:sum-gw-total-progeny-tail}
    Consider $k \ge 1$ disjoint finite binary trees explored independently top-down from their roots: each root is accepted, and each accepted node independently accepts each of its existing children with probability $p \in (0,1/2)$.
    Let $W$ denote the total number of accepted nodes across all $k$ trees, and let $q \doteq 1-p$.
    Then
    \[
        \E{W}
        \le
        \frac{k}{1-2p}.
    \]
    Moreover, for every $t \ge \frac{k}{1-2p}$,
    \[
        \Prob{
            W
            \ge t
        }
        \le
        \PAREN{\frac{q}{p}}^k
        \PAREN{
            \frac{t-k}{t+k}
        }^k
        \PAREN{
            \frac{4pq}{1-k^2/t^2}
        }^t .
    \]
    In particular, when $p = \frac{1}{2e}$, for every $\gamma \in (0,1)$, with probability at least $1-\gamma$,
    \[
        W
        \le
        10k + 4\ln\frac{1}{\gamma} .
    \]
\end{lemma}

\begin{proof}[Proof of Lemma~\ref{lem:sum-gw-total-progeny-tail}]
    In each of the $k$ trees, every accepted node has at most $2$ children, each accepted independently with probability $p$, so its number of accepted children is stochastically dominated by $\Binomial{2}{p}$.
    Coupling the exploration of each tree from above with a Galton--Watson process started from one individual with offspring distribution $\Binomial{2}{p}$ (Definition~\ref{def:galton-watson}) shows that $W$ is stochastically dominated by $\sum_{i\in[k]} T_i$, where $T_1,\ldots,T_k$ are independent total progenies of such processes.
    It therefore suffices to establish all three bounds for $\sum_{i\in[k]} T_i$.

    Let $T$ denote the total progeny of a Galton--Watson process started from one individual with offspring distribution $\Binomial{2}{p}$.
    Since the offspring mean is $2p<1$,
    \[
        \E{T}
        =
        \sum_{j \ge 0} (2p)^j
        =
        \frac{1}{1-2p}.
    \]
    Hence $\E{T_i}=1/(1-2p)$ for every $i \in [k]$ and $\E{\sum_{i\in[k]} T_i} = \frac{k}{1-2p}$.

    Let
    \[
        G(s)
        \doteq
        \E{s^T}
    \]
    be the probability generating function of $T$.
    Since each individual has two potential children, each present independently with probability $p$, we have
    \[
        T
        \stackrel{d}{=}
        1
        +
        B_1 T^{(1)}
        +
        B_2 T^{(2)},
    \]
    where $B_1,B_2$ are independent $\Bernoulli{p}$ random variables, and $T^{(1)},T^{(2)}$ are independent copies of $T$, independent of $B_1,B_2$.
    Therefore,
    \[
        G(s)
        =
        s\paren{q+pG(s)}^2 .
    \]
    Solving this quadratic equation and choosing the branch whose continuous extension to $s=0$ equals $0$, we obtain
    \[
        G(s)
        =
        \frac{
            1 - 2pqs - \sqrt{1-4pqs}
        }{
            2p^2s
        },
        \qquad
        0 \le s \le \frac{1}{4pq}.
    \]

    By independence and Chernoff's bound, for every $s \ge 1$,
    \[
        \Prob{
            \sum_{i \in [k]} T_i
            \ge t
        }
        \le
        \frac{G(s)^k}{s^t}.
    \]
    We optimize the right-hand side over $1 \le s \le 1/(4pq)$.
    Write
    \[
        y \doteq \sqrt{1-4pqs},
        \qquad
        \text{so that}
        \qquad
        s = \frac{1-y^2}{4pq}.
    \]
    The constraint $1 \le s \le 1/(4pq)$ is equivalent to
    \[
        0 \le y \le 1-2p.
    \]
    Under this parametrization,
    \[
        G(s)
        =
        \frac{q}{p}
        \cdot
        \frac{1-y}{1+y}.
    \]
    Hence
    \[
        \frac{G(s)^k}{s^t}
        =
        \PAREN{\frac{q}{p}}^k
        \PAREN{\frac{1-y}{1+y}}^k
        \PAREN{
            \frac{4pq}{1-y^2}
        }^t .
    \]

    The logarithm of the right-hand side, up to terms independent of $y$, is
    \[
        \phi(y)
        \doteq
        k\ln(1-y)
        -
        k\ln(1+y)
        -
        t\ln(1-y^2).
    \]
    Differentiating gives
    \[
        \phi'(y)
        =
        -\frac{k}{1-y}
        -
        \frac{k}{1+y}
        +
        \frac{2ty}{1-y^2}
        =
        \frac{2(ty-k)}{1-y^2}.
    \]
    Thus the minimizer is
    \[
        y
        =
        \frac{k}{t}.
    \]
    This value is feasible because
    \[
        t
        \ge
        k\E{T_i}
        =
        \frac{k}{1-2p}
    \]
    implies
    \[
        \frac{k}{t}
        \le
        1-2p.
    \]

    Plugging $y=k/t$ into the Chernoff bound gives
    \[
        \Prob{
            \sum_{i \in [k]} T_i
            \ge t
        }
        \le
        \PAREN{\frac{q}{p}}^k
        \PAREN{
            \frac{1-k/t}{1+k/t}
        }^k
        \PAREN{
            \frac{4pq}{1-k^2/t^2}
        }^t .
    \]
    Equivalently,
    \[
        \Prob{
            \sum_{i \in [k]} T_i
            \ge t
        }
        \le
        \PAREN{\frac{q}{p}}^k
        \PAREN{
            \frac{t-k}{t+k}
        }^k
        \PAREN{
            \frac{4pq}{1-k^2/t^2}
        }^t .
    \]
    Finally, when $p = \frac{1}{2e}$, we have $\frac{q}{p} = 2e-1$ and $4pq = \frac{2e-1}{e^2}$.
    For any $t \ge 10k$ (which satisfies $t \ge \frac{ke}{e-1} = k\E{T_i}$), we have $\frac{t-k}{t+k} < 1$, $1 - \frac{k^2}{t^2} \ge 0.99$, and $(2e-1)^k \le (2e-1)^{t/10}$, so the right-hand side is at most
    \[
        \PAREN{
            (2e-1)^{1/10} \cdot \frac{2e-1}{0.99 e^2}
        }^t
        \le
        \PAREN{\frac{3}{4}}^t
        \le
        e^{-t/4} .
    \]
    Setting $t = \max\SET{10k,\, 4\ln(1/\gamma)}$ gives $\Prob{\sum_{i\in[k]} T_i \ge t} \le \gamma$, and hence $\sum_{i\in[k]} T_i \le 10k + 4\ln\frac{1}{\gamma}$ with probability at least $1-\gamma$.
    By stochastic domination, the same expectation and tail bounds hold for $W$.
\end{proof}

\newpage
\section{A Summable Laplace-Shift Bound}
\label{app:summable-laplace-shift}

The following strengthening of Lemma~\ref{lem:laplace-one-step-tail} may be useful in variants of the algorithm that use a summable offset instead of a linear depth penalty.

\begin{lemma}
\label{lem:laplace-shift-sum}
    Let $\eps > 0$, $\tau \in \R_+$, and $m \in \N$.
    Let $v_1, \ldots, v_m$ be a sequence such that $v_k \ge \tau$ for every $k \in [m]$.
    Then
    \[
        \sum_{k \in [m]}
        \ln \frac{
            \Prob{
                \LapNoise{1 / \eps}
                + v_k
                + 1
                + \frac{\ln k + 2 \ln(1 + \ln k)}{\eps}
                \ge \tau
            }
        }{
            \Prob{
                \LapNoise{1 / \eps}
                + v_k
                + \frac{\ln k + 2 \ln(1 + \ln k)}{\eps}
                \ge \tau
            }
        }
        \le
        2 \eps .
    \]
\end{lemma}

\begin{proof}[Proof of Lemma~\ref{lem:laplace-shift-sum}]
    For each $k \in [m]$, define
    \[
        s_k
        \doteq
        v_k + \frac{\ln k + 2 \ln(1 + \ln k)}{\eps}.
    \]
    Since $v_k \ge \tau$, we have $s_k \ge \tau$.
    Therefore, by the single-term bound~\eqref{eq:laplace-one-step-tail} in the proof of Lemma~\ref{lem:laplace-one-step-tail},
    \[
        \ln \frac{
            \Prob{\LapNoise{1 / \eps} + s_k + 1 \ge \tau}
        }{
            \Prob{\LapNoise{1 / \eps} + s_k \ge \tau}
        }
        \le
        \eps e^{-\eps(s_k - \tau)} .
    \]
    Moreover,
    \[
        s_k - \tau
        =
        v_k - \tau
        +
        \frac{\ln k + 2 \ln(1 + \ln k)}{\eps}
        \ge
        \frac{\ln k + 2 \ln(1 + \ln k)}{\eps}.
    \]
    Hence,
    \begin{align}
        \sum_{k \in [m]}
        \ln \frac{
            \Prob{
                \LapNoise{1 / \eps}
                + v_k
                + 1
                + \frac{\ln k + 2 \ln(1 + \ln k)}{\eps}
                \ge \tau
            }
        }{
            \Prob{
                \LapNoise{1 / \eps}
                + v_k
                + \frac{\ln k + 2 \ln(1 + \ln k)}{\eps}
                \ge \tau
            }
        }
        &=
        \sum_{k \in [m]}
        \ln \frac{
            \Prob{\LapNoise{1 / \eps} + s_k + 1 \ge \tau}
        }{
            \Prob{\LapNoise{1 / \eps} + s_k \ge \tau}
        }
        \notag \\
        &\le
        \eps
        \sum_{k \in [m]}
        e^{-\eps(s_k - \tau)}
        \notag \\
        &\le
        \eps
        \sum_{k \in [m]}
        \frac{1}{k(1+\ln k)^2}
        \le 2\eps .
    \end{align}

    It remains to justify the last inequality.
    Let
    \[
        f(x)
        \doteq
        \frac{1}{x(1+\ln x)^2}.
    \]
    The function $f$ is nonnegative and decreasing on $[1,\infty)$, since
    \[
        f'(x)
        =
        -
        \frac{3+\ln x}{x^2(1+\ln x)^3}
        \le
        0 .
    \]
    Therefore, by the integral bound for decreasing nonnegative functions,
    \[
        \sum_{k \ge 1} \frac{1}{k(1+\ln k)^2}
        =
        \sum_{k \ge 1} f(k)
        \le
        f(1) + \int_1^\infty f(x) \, dx .
    \]
    Since $f(1)=1$, and under the change of variables $u = 1+\ln x$ we have $du = dx/x$, it follows that
    \begin{align}
        \int_1^\infty \frac{dx}{x(1+\ln x)^2}
        &=
        \int_1^\infty \frac{du}{u^2}
        =
        \PAREN{-\frac{1}{u}}_1^\infty
        =
        1 .
    \end{align}
    Thus,
    \[
        \sum_{k \ge 1} \frac{1}{k(1+\ln k)^2}
        \le
        1 + \int_1^\infty \frac{dx}{x(1+\ln x)^2}
        =
        2 .
    \]
    This completes the proof.
\end{proof}

\newpage
\clearpage
\section{Derivation of the Baseline Bounds}
\label{app:baseline-bounds}

This appendix derives the privacy, accuracy, and expected running-time guarantees for the first three pure-DP baselines summarized in Table~\ref{tab:prefix-discovery-bounds}: level-wise composition with sparse histograms (Section~\ref{app:baseline-levelwise}), the Lumberjack traversal with sparse histograms (Section~\ref{app:baseline-lumberjack}), and the two-sided calibration of PrivTree (Section~\ref{app:baseline-privtree}).
Throughout, we work under add/remove adjacency with parameters $\eps \in (0,1]$, $\tau > 0$, and $\beta \in (0,1)$ on a public binary trie $\FullTrie$ of height $\length = \log_2 d \ge 1$ and size $\card{\FullTrie} = 2d - 1 < 2^{\length + 1}$.
All running times include reading the $n \ge 1$ input records.

\subsection{Level-wise composition with sparse histograms}
\label{app:baseline-levelwise}

At each depth $\ell \in \{0, 1, \dots, \length\}$, the prefix counts $\{\freq{v}\}_{v \in \{0,1\}^\ell}$ form a histogram over the domain $\{0,1\}^\ell$ of size $2^\ell \le d$ with sensitivity $1$ under add/remove adjacency.
Set $\eps_0 \doteq \eps/(\length + 1)$, $\beta_0 \doteq \beta/(\length + 1)$, and $a \doteq \tfrac{1}{\eps_0}\ln\tfrac{d}{\beta_0} = \tfrac{\length+1}{\eps}\ln\tfrac{d(\length+1)}{\beta}$.
We assume $\tau \ge a$, which is without loss of generality up to a factor of $2$ in the additive error: if $\tau < a$, running the algorithm at threshold $a$ instead still yields $\FullHeavyTree{\tau + 2a} \subseteq \FullHeavyTree{2a} \subseteq \OutFullHeavyTree \subseteq \FullTrie = \FullHeavyTree{\tau - 2a}$ in the same expected running time.
Since $2^\ell \le d$, the precondition $\tau \ge \tfrac{1}{\eps_0}\ln\tfrac{2^\ell}{\beta_0}$ of Lemma~\ref{lem:sparse-histogram} holds at every depth $\ell \in \{0, 1, \dots, \length\}$.
We invoke Lemma~\ref{lem:sparse-histogram} independently at each depth $\ell$ with parameters $(\tau, \eps_0, \beta_0)$ to obtain $H_\ell \subseteq \{0,1\}^\ell$, and output the ancestor closure $\OutFullHeavyTree$ of $\bigcup_{\ell=0}^{\length} H_\ell$.

\begin{proposition}
    \label{prop:baseline-levelwise}
    The level-wise sparse-histogram algorithm is purely $\eps$-DP, runs in $O(n\length)$ expected time, and outputs an ancestor-closed subtree $\OutFullHeavyTree \subseteq \FullTrie$ satisfying $\FullHeavyTree{\tau + \alpha} \subseteq \OutFullHeavyTree \subseteq \FullHeavyTree{\tau - \alpha}$ with probability at least $1 - \beta$, where $\alpha = O\!\left(\tfrac{\length}{\eps}\bigl(\length + \ln\tfrac{1}{\beta}\bigr)\right)$.
\end{proposition}

\begin{proof}
    \emph{Privacy.}
    Each of the $\length + 1$ calls to Lemma~\ref{lem:sparse-histogram}(i) is $\eps_0$-DP, so $(H_0, \dots, H_\length)$ is purely $(\length + 1)\eps_0 = \eps$-DP by basic composition (Lemma~\ref{lem:dp-composition}(ii)), and taking the ancestor closure is post-processing (Lemma~\ref{lem:dp-composition}(i)).

    \emph{Accuracy.}
    Since $\tfrac{1}{\eps_0}\ln\tfrac{2^\ell}{\beta_0} \le a$ for every $\ell \le \length$, Lemma~\ref{lem:sparse-histogram}(ii) and a union bound over all $\length + 1$ depths imply that, with probability at least $1 - (\length + 1)\beta_0 = 1 - \beta$, every depth $\ell$ satisfies $\{v \in \{0,1\}^\ell : \freq{v} \ge \tau + a\} \subseteq H_\ell \subseteq \{v \in \{0,1\}^\ell : \freq{v} \ge \tau - a\}$.
    By prefix monotonicity, ancestor closure preserves both inclusions, yielding $\FullHeavyTree{\tau + a} \subseteq \OutFullHeavyTree \subseteq \FullHeavyTree{\tau - a}$ with $\alpha = a = O\!\left(\tfrac{\length}{\eps}\bigl(\length + \ln\tfrac{1}{\beta}\bigr)\right)$ (since $\ln d = \length\ln 2$ and $\ln(\length + 1) \le \length$).

    \emph{Running time.}
    Reading the $n$ records and building the trie of occupied (positive-count) prefixes grouped by depth takes $O(n\length)$ time, with $\sum_{\ell=0}^{\length} n_{\mathrm{occ},\ell} \le n(\length + 1)$ occupied nodes in total.
    By Lemma~\ref{lem:sparse-histogram}(iii), running the sparse histogram across all $\length + 1$ depths takes $\sum_{\ell=0}^{\length} O(n_{\mathrm{occ},\ell} + 1) = O(n\length)$ expected time and outputs at most $\sum_{\ell=0}^{\length} \beta_0/2 = \beta/2$ zero-count prefixes in expectation.
    Inserting the root-to-node paths of these zero-count successes into the occupied trie takes $O(\length)$ expected time, producing a stored trie of $O(n\length)$ expected size on which a single postorder pass computes $\OutFullHeavyTree$ in $O(n\length)$ expected time.
\end{proof}

\subsection{Lumberjack traversal with sparse histograms}
\label{app:baseline-lumberjack}

Level-wise composition (Section~\ref{app:baseline-levelwise}) tests all $\length + 1$ depths along every root-to-leaf path, incurring a composition factor of $\length + 1$.
Consider first a single root-to-leaf path of $\length + 1$ nodes: because prefix frequencies are nonincreasing down the path, locating the Heavy-to-Light transition does not require testing every depth.
Instead, \emph{binary search} tests the midpoint depth $\ell$: if the node tests Heavy, all shallower ancestors are resolved as Heavy and search continues on the deeper half; if it tests Light, all deeper descendants are resolved as Light and search continues on the shallower half.
Repeatedly halving the depth interval locates the transition in at most $m \doteq \ceil{\log_2(\length + 2)}$ tests along the path.

On the full trie $\FullTrie$, different root-to-leaf paths may transition at different depths.
The Lumberjack traversal~\citep[Algorithm~1]{DBLP:journals/corr/abs-2605-22756} executes this binary search \emph{in parallel} across all paths (Algorithm~\ref{alg:lumberjack}): on a depth interval $[\ell_{\min}, \ell_{\max}]$, it tests all currently unlabeled nodes at the midpoint depth $\ell = \floor{(\ell_{\min} + \ell_{\max})/2}$ against $\tau$ with independent $\LapNoise{1/\eps_0}$ noise (where $\eps_0 \doteq \eps/m$), propagates Heavy labels upward to all ancestors and Light labels downward to all descendants, and then recurses on both $[\ell_{\min}, \ell - 1]$ and $[\ell + 1, \ell_{\max}]$.
Setting $\beta_0 \doteq \beta/(\length + 1)$ and $a \doteq \tfrac{1}{\eps_0}\ln\tfrac{d}{\beta_0} = \tfrac{m}{\eps}\ln\tfrac{d(\length+1)}{\beta}$, we again assume $\tau \ge a$ (without loss of generality up to a factor of $2$ in the error, as in Section~\ref{app:baseline-levelwise}).
Although Algorithm~\ref{alg:lumberjack} recurses on both halves globally, labeling the midpoint along any single root-to-leaf path resolves either its upper or lower half, so at most $m$ nodes are tested on that path.

\begin{algorithm}[t]
    \caption{Lumberjack parallel binary search on $\FullTrie$}
    \label{alg:lumberjack}
    \begin{algorithmic}[1]
        \State \textbf{Input:} Public binary trie $\FullTrie$ of height $\length$, threshold $\tau > 0$, privacy parameter $\eps \in (0,1]$.
        \State Set $m \gets \ceil{\log_2(\length + 2)}$ and $\eps_0 \gets \eps/m$.
        \State Mark every node in $\FullTrie$ as Unlabeled; call \Call{Search}{$0, \length$}.
        \State \Return $\OutFullHeavyTree \gets \{v \in \FullTrie : v \text{ is labeled Heavy}\}$.
        \Procedure{Search}{$\ell_{\min}, \ell_{\max}$}
            \If{$\ell_{\min} > \ell_{\max}$}
                \State \Return
            \EndIf
            \State $\ell \gets \floor{(\ell_{\min} + \ell_{\max})/2}$.
            \For{each Unlabeled node $v \in \FullTrie$ at depth $\ell$}
                \State Draw $Z_v \sim \LapNoise{1/\eps_0}$ independently.
                \If{$\freq{v} + Z_v \ge \tau$}
                    \State Label $v$ and all its ancestors Heavy.
                \Else
                    \State Label $v$ and all its descendants Light.
                \EndIf
            \EndFor
            \State \Call{Search}{$\ell_{\min}, \ell - 1$}.
            \State \Call{Search}{$\ell + 1, \ell_{\max}$}.
        \EndProcedure
    \end{algorithmic}
\end{algorithm}

\begin{proposition}
    \label{prop:baseline-lumberjack}
    Algorithm~\ref{alg:lumberjack} is purely $\eps$-DP, outputs an ancestor-closed subtree $\OutFullHeavyTree \subseteq \FullTrie$ satisfying $\FullHeavyTree{\tau + \alpha} \subseteq \OutFullHeavyTree \subseteq \FullHeavyTree{\tau - \alpha}$ with probability at least $1 - \beta$ for $\alpha = O\!\left(\tfrac{\ln(\length+1)}{\eps}\bigl(\length + \ln\tfrac{1}{\beta}\bigr)\right)$, and can be simulated in $O(n\length)$ expected time.
\end{proposition}

\begin{proof}
    \emph{Privacy.}
    Adding or removing one record changes $\freq{v}$ by $1$ only along its root-to-leaf path $\Path$.
    In every call \Call{Search}{$\ell_{\min}, \ell_{\max}$}, processing the midpoint depth $\ell$ leaves the node on $\Path$ at depth $\ell$ labeled either Heavy (resolving $[\ell_{\min}, \ell]$ on $\Path$) or Light (resolving $[\ell, \ell_{\max}]$ on $\Path$), so successive halving of $\length + 1$ depths ensures that at most $m = \ceil{\log_2(\length + 2)}$ nodes on $\Path$ are ever tested~\citep[Lemma~3]{DBLP:journals/corr/abs-2605-22756}.
    Because each test is an independent $\eps_0$-DP thresholded Laplace check (Lemmas~\ref{lem:laplace-mechanism} and~\ref{lem:dp-composition}(i)) and all tests outside $\Path$ are unaffected, basic composition and post-processing (Lemma~\ref{lem:dp-composition}) yield pure $m\eps_0 = \eps$-DP.

    \emph{Accuracy.}
    By the Laplace tail inequality and a union bound over $\FullTrie$ (using $\card{\FullTrie} = 2d - 1 < d(\length + 1)$ for $\length \ge 1$), the event $\max_{v \in \FullTrie} \abs{Z_v} < a$ fails with probability at most $\card{\FullTrie}\, e^{-\eps_0 a} < d(\length + 1)\cdot \tfrac{\beta}{d(\length + 1)} = \beta$.
    Conditioned on this event, every tested node with $\freq{v} \ge \tau + a$ tests Heavy and every tested node with $\freq{v} < \tau - a$ tests Light; by prefix monotonicity, neither upward Heavy propagation nor downward Light propagation can mislabel such nodes.
    Hence $\FullHeavyTree{\tau + a} \subseteq \OutFullHeavyTree \subseteq \FullHeavyTree{\tau - a}$, where $\OutFullHeavyTree$ is ancestor-closed by upward Heavy propagation and $\alpha = a = O\!\left(\tfrac{\ln(\length+1)}{\eps}\bigl(\length + \ln\tfrac{1}{\beta}\bigr)\right)$ (as $m = \Theta(\ln(\length+1))$, $\ln d = \length\ln 2$, and $\ln(\length + 1) \le \length$).

    \emph{Running time.}
    Because the noises $Z_v$ are independent across nodes, pre-sampling the passing sets $H_\ell = \{v \in \{0,1\}^\ell : \freq{v} + Z_v \ge \tau\}$ up front and checking $v \in H_\ell$ whenever \textproc{Search} tests $v$ preserves the exact output distribution of Algorithm~\ref{alg:lumberjack}.
    Since $\tau \ge a \ge \tfrac{1}{\eps_0}\ln\tfrac{2^\ell}{\beta_0}$ at every depth $\ell$, invoking Lemma~\ref{lem:sparse-histogram}(iii) across all $\length + 1$ depths with parameters $(\tau, \eps_0, \beta_0)$ and inserting the root-to-node paths of all zero-count successes into the occupied trie (as in Proposition~\ref{prop:baseline-levelwise}) takes $O(n\length)$ expected time and yields an ancestor-closed stored trie $\Tree_{\mathrm{st}}$ of $O(n\length)$ expected size.
    Every node outside $\Tree_{\mathrm{st}}$ lies outside $\bigcup_{\ell=0}^{\length} H_\ell$ (testing Light) and has no descendants in $\Tree_{\mathrm{st}}$ (as $\Tree_{\mathrm{st}}$ is ancestor-closed), so omitted nodes can neither propagate Heavy upward nor Light downward into $\Tree_{\mathrm{st}}$.
    Executing \Call{Search}{$0, \length$} strictly on $\Tree_{\mathrm{st}}$---grouping nodes by depth and halting propagation at already labeled nodes---therefore produces $\OutFullHeavyTree$ with the exact same distribution in $O(\card{\Tree_{\mathrm{st}}}) = O(n\length)$ expected time.
\end{proof}

\subsection{Two-sided calibration of PrivTree}
\label{app:baseline-privtree}

The PrivTree mechanism~\citep[Algorithm~2]{DBLP:conf/sigmod/ZhangXX16} uses the same top-down queue exploration as Algorithm~\ref{alg:private-trie-exploration}: each visited node $v \in \FullTrie$ is tested via its truncated score $s(v) = \max\{\freq{v} - b\,\depth(v),\, \tau - b\}$ plus independent noise $Z_v \sim \LapNoise{\lambda}$ against $\tau$, and its children are expanded whenever $s(v) + Z_v \ge \tau$.
To achieve two-sided accuracy directly, however, PrivTree must set $b \gg \lambda$ (unlike Algorithm~\ref{alg:private-trie-exploration}'s $b = \lambda = 1/\eps$) so that nodes with count below $\tau - b$ fail their noisy tests with high probability.
Because the number of visited nodes can be bounded either by $\card{\FullTrie} < 2^{\length+1}$ or in terms of $\eps n$ (Proposition~\ref{prop:baseline-privtree}), Algorithm~\ref{alg:privtree-calibrated} first spends privacy budget $\eps/2$ to release a private upper bound $U$ on $\eps n$, and then runs the PrivTree loop with the remaining $\eps/2$ budget using the smaller of the two bounds.

\begin{algorithm}[t]
    \caption{Two-sided calibrated PrivTree on $\FullTrie$}
    \label{alg:privtree-calibrated}
    \begin{algorithmic}[1]
        \State \textbf{Input:} Public binary trie $\FullTrie$ with root $\Root$ and height $\length$, threshold $\tau > 0$, privacy parameter $\eps \in (0,1]$, failure probability $\beta \in (0,1)$.
        \State Draw $Z_0 \sim \LapNoise{2}$ and set $U \gets \max\bigl\{0,\, \eps n + Z_0 + 2\ln\tfrac{2}{\beta}\bigr\}$.
        \State Set $\lambda \gets 8/\eps$ and $b \gets \lambda \min\bigl\{(\length + 1)\ln 2 + \ln\tfrac{2}{\beta},\; \ln\tfrac{16(1 + U)}{\beta}\bigr\}$.
        \State Initialize $\OutFullHeavyTree \gets \emptyset$ and queue $Q \gets \{\Root\}$.
        \While{$Q$ is nonempty}
            \State Pop a node $v$ from $Q$.
            \State Set $s(v) \gets \max\{\freq{v} - b\,\depth(v),\, \tau - b\}$ and draw $Z_v \sim \LapNoise{\lambda}$ independently.
            \If{$s(v) + Z_v \ge \tau$}
                \State Add $v$ to $\OutFullHeavyTree$, and push every child of $v$ in $\FullTrie$ (if any) into $Q$.
            \EndIf
        \EndWhile
        \State \Return $\OutFullHeavyTree$.
    \end{algorithmic}
\end{algorithm}

\begin{proposition}
    \label{prop:baseline-privtree}
    Algorithm~\ref{alg:privtree-calibrated} is purely $\eps$-DP, runs in $O(n\length)$ expected time, and with probability at least $1 - \beta$ outputs an ancestor-closed subtree $\OutFullHeavyTree \subseteq \FullTrie$ satisfying
    \[
        \FullHeavyTree{\tau + (\length+1)b}
        \subseteq \OutFullHeavyTree \subseteq \FullHeavyTree{\tau - b}.
    \]
    In particular, its simultaneous two-sided error is $O\!\left(\tfrac{\length}{\eps}\bigl(\min\{\length, \ln(n+1)\} + \ln\tfrac{1}{\beta}\bigr)\right)$.
\end{proposition}

\begin{proof}
    We establish privacy, two-sided accuracy, and expected running time in turn.

    \subsubsection*{\bf Privacy.}
    Under add/remove adjacency, $\eps n$ has global sensitivity $\eps$, so $\eps n + Z_0$ with $Z_0 \sim \LapNoise{2}$ satisfies $(\eps/2)$-DP by the Laplace mechanism (Lemma~\ref{lem:laplace-mechanism}), and $U$ is $(\eps/2)$-DP by post-processing (Lemma~\ref{lem:dp-composition}(i)).
    Next, condition on any realization of $U \ge 0$, which fixes $\lambda = 8/\eps$ and $b$, and write $\eps' \doteq 1/\lambda = \eps/8$.
    Since $\length \ge 1$, $\beta \in (0,1)$, $U \ge 0$, and $\eps \le 1$, both $(\length + 1)\ln 2 + \ln(2/\beta)$ and $\ln(16(1 + U)/\beta)$ exceed $1$, giving $b > \lambda = 1/\eps' \ge 8 > 1$.

    Consider neighboring datasets $\DataSet, \DataSet'$ where $\DataSet$ adds a single record along a root-to-leaf path $\Path$ in $\FullTrie$, and fix any ancestor-closed output $\Tree \subseteq \FullTrie$ with outer boundary $\OutBound{\Tree}$ (all nodes in $\FullTrie \setminus \Tree$ whose parent lies in $\Tree$, with $\OutBound{\emptyset} = \{\Root\}$).
    For each node $v \in \FullTrie$, write $a_{\DataSet}(v) \doteq \freq[\DataSet]{v} - b\,\depth(v)$, $s_{\DataSet}(v) \doteq \max\{a_{\DataSet}(v),\, \tau - b\}$, and $q_{\DataSet}(v) \doteq \Prob{s_{\DataSet}(v) + Z_v \ge \tau}$ (and analogously for $\DataSet'$).
    Since the noises $Z_v \sim \LapNoise{1/\eps'}$ are independent across nodes and every $v \notin \Path$ has $q_{\DataSet}(v) = q_{\DataSet'}(v)$, all factors outside $\Path$ cancel in the output likelihood ratio, leaving
    \[
        \ln\frac{\Prob{\OutFullHeavyTree(\DataSet) = \Tree \;\middle|\; U}}{\Prob{\OutFullHeavyTree(\DataSet') = \Tree \;\middle|\; U}}
        = \sum_{v \in \Tree \cap \Path} \ln\frac{q_{\DataSet}(v)}{q_{\DataSet'}(v)}
        + \sum_{v \in \OutBound{\Tree} \cap \Path} \ln\frac{1 - q_{\DataSet}(v)}{1 - q_{\DataSet'}(v)} ,
    \]
    and symmetrically for the reverse log-ratio.
    Along $\Path$, we have $0 \le s_{\DataSet}(v) - s_{\DataSet'}(v) \le 1$ and $Z_v \sim \LapNoise{1/\eps'}$, so every node $v \in \Path$ satisfies $0 \le \ln\frac{q_{\DataSet}(v)}{q_{\DataSet'}(v)} \le \eps'$ and $0 \le \ln\frac{1 - q_{\DataSet'}(v)}{1 - q_{\DataSet}(v)} \le \eps'$.
    Partitioning the tested nodes along $\Path$ into three disjoint groups:
    \begin{enumerate}[label=(\roman*),leftmargin=7mm]
        \item \emph{Failed outer-boundary nodes ($v \in \OutBound{\Tree} \cap \Path$).}
        Because $\Tree$ is ancestor-closed, $\Path$ intersects $\OutBound{\Tree}$ in at most one node, which contributes at most $0$ to the forward log-ratio and at most $\eps'$ to the reverse log-ratio.
        \item \emph{Below-threshold passing nodes ($v \in \Tree \cap \Path$ with $s_{\DataSet'}(v) < \tau$).}
        Each such node contributes at most $0$ to the reverse log-ratio.
        In the forward log-ratio, a nonzero contribution requires $s_{\DataSet}(v) > s_{\DataSet'}(v)$, which occurs only when $\tau - b - 1 < a_{\DataSet'}(v) < \tau$.
        Since this open interval has length $b + 1 < 2b$ (as $b > 1$) and $a_{\DataSet'}(v)$ decreases by at least $b$ per level down $\Path$, at most two nodes along $\Path$ lie in this interval, contributing at most $2\eps'$ in total.
        \item \emph{Above-threshold passing nodes ($v \in \Tree \cap \Path$ with $s_{\DataSet'}(v) \ge \tau$).}
        Each such node contributes at most $0$ to the reverse log-ratio.
        In the forward log-ratio, every such node satisfies $s_{\DataSet'}(v) = a_{\DataSet'}(v) \ge \tau$ and $s_{\DataSet}(v) = s_{\DataSet'}(v) + 1$, decreasing by at least $b > 1/\eps'$ per level down $\Path$; applying Lemma~\ref{lem:laplace-one-step-tail} (with parameter $\eps'$) bounds their total contribution by $\eps'/(1 - e^{-1})$.
    \end{enumerate}
    Summing the three groups bounds the forward log-ratio by $2\eps' + \eps'/(1 - e^{-1}) < 4\eps' = \eps/2$ and the reverse log-ratio by $\eps' < \eps/2$.
    Hence the PrivTree loop is $(\eps/2)$-DP conditioned on $U$, and basic composition (Lemma~\ref{lem:dp-composition}(ii)) yields pure $\eps$-DP.

    \subsubsection*{\bf Accuracy.}
    Let $\cE_1$ denote the event $\eps n \le U \le \eps n + 4\ln(2/\beta)$.
    Since $Z_0 \sim \LapNoise{2}$, we have $\Prob{\abs{Z_0} > 2\ln(2/\beta)} = e^{-\ln(2/\beta)} = \beta/2$, so $\Prob{\cE_1} \ge 1 - \beta/2$.

    Condition on any realization of $U$ satisfying $\cE_1$, and define $\cC \doteq \{v \in \FullTrie : \freq{v} - b\,\depth(v) > \tau - b\}$.
    By prefix monotonicity, $\cC$ is ancestor-closed (possibly empty), and its outer boundary $\OutBound{\cC}$ consists of all first nodes encountered outside $\cC$.
    Every leaf $v$ of $\cC$ at depth $j \ge 2$ satisfies $\freq{v} > \tau + (j - 1)b > (j - 1)b$ (as $\tau > 0$) and accounts for $j - 1 < \freq{v}/b$ nodes at depth at least $2$ on its root-to-$v$ path.
    Because distinct leaves of $\cC$ cover disjoint subsets of records, summing over all leaves at depth at least $2$ gives at most $n/b$ nodes in $\cC$ at depth at least $2$; adding $\Root$ and at most two nodes at depth $1$ yields $\card{\cC} \le 3 + n/b$.
    Since every node in $\cC \cup \OutBound{\cC}$ is either $\Root$ or a child of a node in $\cC$ (and $\FullTrie$ is binary), using $b > 8/\eps > 2/\eps$ and $\eps n \le U$ on $\cE_1$ gives
    \[
        \card{\cC \cup \OutBound{\cC}}
        \le 1 + 2\card{\cC}
        \le 7 + \frac{2n}{b}
        \le 7 + U
        < 8(1 + U) .
    \]
    Together with the trivial bound $\card{\cC \cup \OutBound{\cC}} \le \card{\FullTrie} < 2^{\length + 1}$, we obtain $\card{\cC \cup \OutBound{\cC}} < \min\{2^{\length + 1},\, 8(1 + U)\}$.

    Because Algorithm~\ref{alg:privtree-calibrated} sets $b$ so that $e^{-b/\lambda} = \beta / \bigl(2\min\{2^{\length+1},\, 8(1 + U)\}\bigr)$, a union bound and the Laplace tail inequality yield
    \[
        \Prob{\max_{v \in \cC \cup \OutBound{\cC}} \abs{Z_v} \ge b \;\middle|\; U}
        \le \card{\cC \cup \OutBound{\cC}}\, e^{-b/\lambda}
        < \frac{\beta}{2} .
    \]
    By a union bound over $\cE_1$ and this noise event, both hold simultaneously with probability at least $1 - \beta$.
    On this combined event:
    \begin{itemize}[leftmargin=6mm]
        \item \emph{Upper inclusion ($\OutFullHeavyTree \subseteq \FullHeavyTree{\tau - b}$).}
        Every node $v \in \OutBound{\cC}$ sits at the floor $s(v) = \tau - b$ and satisfies $s(v) + Z_v < \tau$, so exploration never enters $\FullTrie \setminus \cC$.
        Hence every reported node $v \in \OutFullHeavyTree$ lies in $\cC$ and satisfies $\freq{v} > \tau - b + b\,\depth(v) \ge \tau - b$.
        \item \emph{Lower inclusion ($\FullHeavyTree{\tau + (\length+1)b} \subseteq \OutFullHeavyTree$).}
        If $\freq{v} \ge \tau + (\length + 1)b$, then $v$ and every ancestor $u$ of $v$ lie in $\cC$ with $s(u) \ge \tau + b$, so $s(u) + Z_u > \tau$ and every node along the root-to-$v$ path passes in top-down order.
    \end{itemize}
    Finally, on $\cE_1$ we have $1 + U \le 1 + n + 4\ln(2/\beta)$ (since $\eps \le 1$), so the definition of $b$ in Algorithm~\ref{alg:privtree-calibrated} gives
    \[
        (\length + 1)b
        = O\!\left(\frac{\length}{\eps}\Bigl(\min\{\length,\, \ln(n+1)\} + \ln\frac{1}{\beta}\Bigr)\right) .
    \]

    \subsubsection*{\bf Running time.}
    Counting $n$, sampling $U$, and indexing all occupied prefixes takes $O(n\length)$ time and creates at most $n(\length + 1)$ occupied nodes.
    Whenever the exploration steps into an empty child of an occupied node, that child and every node in its subtree have $\freq{v} = 0$ and therefore attain the floor score $s(v) = \tau - b$.
    Each visited node in such an empty subtree passes independently with probability $p = e^{-b/\lambda}/2$ and spawns at most two child tests upon passing.
    Conditioned on any realization of $U \ge 0$, because $b/\lambda > 1$, we have $2p = e^{-b/\lambda} < e^{-1} < 1/2$, so the expected number of nodes tested in a single empty subtree is at most $\sum_{j \ge 0} (2p)^j \le 2$.
    Each of the $O(n\length)$ occupied nodes has at most two empty children, so the total expected running time is $O(n\length)$.
\end{proof}

\end{document}